\documentclass[pdflatex,sn-basic]{sn-jnl}

\usepackage{amsmath}
\usepackage{amssymb}
\usepackage{xurl}
\usepackage{bbm}
\usepackage[title]{appendix}
\usepackage{comment}
\usepackage{amsthm}
\usepackage{float}
\usepackage{booktabs}
\usepackage{tabularx}
\usepackage{multirow}
\usepackage{colortbl}
\usepackage{threeparttable}
\usepackage{longtable}
\usepackage{siunitx}
\usepackage{pdflscape}
\usepackage{keyval}
\DeclareMathOperator{\FEF}{FEF}
\DeclareMathOperator{\attr}{attr}

\DeclareFontShape{T1}{cmr}{m}{scit}{<->ssub*cmr/m/scsl}{}
\usepackage{graphicx}

\usepackage[T1]{fontenc}

\usepackage{xcolor}

\usepackage[ruled,vlined]{algorithm2e}

\usepackage{hyperref}
\usepackage{bookmark}
\usepackage{cleveref}

\usepackage{microtype}

\microtypesetup{nopatch=footnote, protrusion=false}
\usepackage{enumitem}

\definecolor{rowgray}{gray}{0.93}
\definecolor{rowblue}{RGB}{235,242,250}
\definecolor{linkred}{RGB}{180,30,30}

\hypersetup{
  colorlinks = true,
  linkcolor = linkred,
  citecolor  = linkred,
  urlcolor   = linkred,
  pdfauthor  = {Faisal Baber, Dmitry I. Ignatov and Majid Sohrabi},
  pdftitle   = {HAFAR: Hallucination-Aware Filtering and Augmentation Refinement for LLM-Augmented Recommender Systems}
}

\crefname{table}{Table}{Tables}
\crefname{figure}{Fig.}{Figs.}
\Crefname{figure}{Fig.}{Figs.}
\crefname{equation}{Equation}{Equations}
\crefname{algorithm}{Algorithm}{Algorithms}
\crefname{section}{Section}{Sections}

\newcommand{\Gfilt}{G_{\mathrm{filtered}}}
\newcommand{\Gsyn}{G_{\mathrm{syn}}}

\newcommand{\Hsc}{H(u)}

\newcommand{\EU}{\mathcal{U}}
\newcommand{\EI}{\mathcal{I}}
\newcommand{\EP}{\mathcal{P}}

\newcommand{\C}[1]{\textsc{C#1}}
\usepackage{tikz}

\newcommand{\gate}[1]{\textbf{Gate~#1}}

\newcommand{\Sup}{\textsc{S}}
\newcommand{\Con}{\textsc{C}}
\newcommand{\Unv}{\textsc{U}}
\newcommand{\LC}{\textsc{LC}}

\newcommand{\NDCG}[1]{\text{NDCG@}#1}
\newcommand{\HR}[1]{\text{HR@}#1}
\newcommand{\ARP}{\text{ARP}}
\newcommand{\LTC}{\text{LTC}}
\newcommand{\CC}{\text{CC}}
\newcommand{\Gini}{\text{Gini}}

\newcommand{\tauH}{\tau}
\newcommand{\tauS}{\tau_{\mathrm{S}}}
\newcommand{\tauC}{\tau_{\mathrm{C}}}
\newcommand{\minSF}{\delta_{\mathrm{seed}}}
\newcommand{\lambdaUV}{\lambda}

\usepackage[section]{placeins}
\begin{document}
\title[HAFAR]{HAFAR: Hallucination-Aware Filtering and Augmentation Refinement for LLM-Augmented Recommender Systems}

\author[1]{\fnm{Faisal} \sur{Baber}}\email{fbaber@edu.hse.ru}
\author*[1]{\fnm{Dmitry I.} \sur{Ignatov}}\email{dignatov@hse.ru}
\author*[1]{\fnm{Majid} \sur{Sohrabi}}\email{msohrabi@hse.ru}

\affil[1]{\orgdiv{Faculty of Computer Science}, \orgname{HSE University}, \orgaddress{\street{Pokrovsky boulevard 11}, \city{Moscow}, \postcode{109028}, \country{Russia}}}

\abstract{Large language models (LLMs) are increasingly used to generate synthetic user profiles that become training edges for recommender systems, yet the preference claims in these profiles are rarely checked against the user's own behaviour. We propose HAFAR (Hallucination-Aware Filtering and Augmentation Refinement), a pre-training filter that audits each LLM-generated claim against the user's own interaction history before any synthetic edge enters the training graph. HAFAR combines a four-category claim taxonomy (Supported, Contradicted, Unverifiable, Label-Unstable) built on an explicit evidence function, a per-user H-score, and a three-gate filter on user reliability, claim support, and cross-seed stability. On MovieLens-1M, na\"{\i}ve augmentation raises Average Recommendation Popularity (ARP) by 62.1 units and lowers Long-Tail Coverage (LTC) by 0.025 ($p < 0.001$ for ARP), while normalised discounted cumulative gain (NDCG@10) rises by 0.009, so an accuracy-only comparison would select the harmful configuration. HAFAR removes 91.3\% of the ARP increase, restores LTC to the no-augmentation level, and leaves NDCG@10 not significantly different from it ($p = 0.45$). On Amazon-Books, na\"{\i}ve augmentation raises ARP by 17.7 units and lowers NDCG@10; the filtered condition reduces ARP below the baseline, but it also changes the item-selection rule and the training length, so we do not attribute that gain to filtering alone. In a three-period retraining simulation, the ARP excess of na\"{\i}ve augmentation persists in every period on Amazon-Books and is confined to the first period on MovieLens-1M. The filter acts on the training data and needs no change to the recommender, although we evaluate LightGCN only.}

\keywords{Recommender systems, LLM hallucination, Popularity bias, Data augmentation, Hallucination taxonomy, Feedback loop}
\maketitle

%% ============================================================
%%  SECTION 1 — Introduction
%% ============================================================

\section{Introduction}
\label{sec:intro}

Consider a user whose rated films are 80\% horror films. A large language model (LLM), prompted with this user's rating history, generates a preference profile stating that the user ``loves Romance and Drama.''
Those two claims have little or no support in the user's own interaction history, but the recommender system does not know
that: it sees a training signal, trusts it, and adjusts its embeddings accordingly.
The bias is silent, systematic, and persistent, and such failures
are difficult to detect using standard ranking metrics alone: the
model simply learns the wrong pattern.

This scenario is not hypothetical: it can arise whenever LLMs are used to generate synthetic user profiles for recommender
system training, a practice that has grown rapidly as
practitioners seek to address data sparsity and cold-start
limitations~\citep{llmrec2024}.
The appeal is clear: LLMs carry vast world knowledge, can reason
about user preferences from minimal context, and generate
structured output at low cost.
However, to our knowledge, current pipelines rarely verify whether LLM-generated preference claims are consistent with users' actual interaction histories before those claims become training edges. In our experiments with Mistral-7B-Instruct-v0.3, 25.9\% of the claims generated for MovieLens-1M users are contradicted by the user's own records (interaction history or demographic metadata), and 45.7\% of the claims generated for Amazon-Books users cannot be verified, almost all of them because the user has fewer than five training items (\cref{sec:step2}).

The standard assumption is that if the LLM generates a
plausible-sounding preference profile, that profile is good
enough to train on.
This assumption does not hold: LLMs
hallucinate~\citep{halueval2023}, and in the recommender context
hallucination is not just a text fluency problem, it is a
training data quality problem.
A fabricated genre preference, injected as a synthetic
user--item interaction, biases the learned embedding space in a
direction the real user would never endorse, inflating item
popularity bias and suppressing long-tail coverage in ways that accuracy metrics can miss and, on MovieLens-1M, even reward.
On MovieLens-1M the effect is not marginal: average recommendation popularity (ARP) rises by 3.6\% and long-tail coverage (LTC) falls by one third, a systematic shift toward popular items at the expense of the niche recommendations that long-tail users need.

\textsc{HAFAR} addresses this upstream: our starting point is a
formal four-category hallucination taxonomy for
\textsc{LLM}-generated preference claims:
Supported~(\textsc{S}), where a claim is evidenced by the user's
actual interaction history; Contradicted~(\textsc{C}), where the
claim is directly falsified by that history; Unverifiable~(\textsc{U}),
where no evidence exists to confirm or deny the assertion; and
Label-Unstable~(\textsc{LC}), where the claim is generated in fewer than half of the valid
generation seeds, signalling stochastic noise rather than genuine
preference.
Each claim is evaluated against the user's verified interaction
history through a formal evidence function, and claim-level
outcomes are aggregated into a per-user H-score, a single
interpretable diagnostic for how hallucination-prone a given
user's \textsc{LLM} profile is; the evidence function and H-score
are defined formally in \cref{sec:formulation}.
Across both datasets, a substantial share of generated claims is Contradicted or Unverifiable (29.9\% on MovieLens-1M, 48.7\% on Amazon-Books), but for different reasons: on MovieLens-1M most of these claims are Contradicted, whereas on Amazon-Books 92.6\% of them are Unverifiable claims from users with fewer than five training items.

Armed with these diagnostics, we build a three-gate pre-training
filter: \gate{1} removes any user whose H-score exceeds a
threshold $\tauH$, \gate{2} operates at the claim level,
retaining only Supported genre claims, and \gate{3} applies
cross-seed consensus, discarding any claim that does not receive
an \textsc{S} label in at least 50\% of valid generation seeds.
Only the pairs that survive all three gates are injected into the
training graph; LightGCN is then retrained from scratch on this
filtered augmentation.
We validate this pipeline through a single-period comparison
against a no-augmentation baseline and a naïve-augmentation
baseline, and through a three-period deployment simulation in
which each period's recommendations feed the next period's
training data~\citep{mansoury2020,chaney2018}, testing whether
the harm and the filter's mitigation persist under retraining.

HAFAR differs from recent work on unreliable LLM-generated interactions in what it checks and when. Methods such as LLMSeR~\citep{sun2025llmser}, LLM-I2I~\citep{feng2025llmi2i}, and LLMHNI~\citep{song2026hard} rely on an LLM-based or learned component to filter or down-weight noisy generated interactions, and the diagnostic study of Park et al.~\citeyearpar{park2026echoes} measures how LLM components amplify popularity bias under feedback loops. HAFAR instead tests each generated preference claim against an evidence function computed from the user's own interaction history, assigns it a typed label, and removes the claim before it can create a training edge. To our knowledge, this claim-level audit against per-user evidence, together with the evaluation of its effect on popularity and diversity across retraining periods, has not been reported before.

The contributions of this work are as follows:

\sloppy
\begin{enumerate}[label=(\roman*)]

    \item We show on two datasets (MovieLens-1M and Amazon-Books) that na\"{\i}ve LLM profile augmentation raises ARP (by 3.6\% and 13.4\%) and lowers LTC (by 33.1\% and 2.1\%) relative to the no-augmentation baseline C0. On MovieLens-1M, NDCG@10 rises significantly under na\"{\i}ve augmentation (+4.1\%, $p = 0.006$), so an accuracy-only comparison would select the harmful configuration; on Amazon-Books NDCG@10 falls by 7.0\%.

    \item We introduce a four-category taxonomy of LLM-generated preference claims (S/C/U/LC) with a formal evidence function $E(u,n,v)$ and a per-user H-score $H(u)$, providing a quantitative diagnostic of claim reliability in LLM-generated recommender profiles ($\bar{H}_{0.5} = 0.29$ on MovieLens-1M; $\bar{H}_{0.5} = 0.26$ on Amazon-Books). The taxonomy separates claims contradicted by the user's records (25.9\% of claims on MovieLens-1M, 3.0\% on Amazon-Books) from claims that the history cannot verify (3.9\% and 45.7\%).

    \item We propose a three-gate pre-training H-filter. On MovieLens-1M, condition C2 recovers 91.3\% of the ARP increase introduced by C1 and restores LTC to the C0 level, and its NDCG@10 is not significantly different from C0 (Wilcoxon $p = 0.45$). On Amazon-Books, C2 lowers ARP below C0, but its item-selection rule differs from C1, so that gain is not attributable to filtering alone.

    \item We present a three-period retraining simulation in which the ARP excess of na\"{\i}ve augmentation persists in every period on Amazon-Books but is statistically detectable only in the first period on MovieLens-1M ($p = 0.80$ and $p = 0.95$ in periods 2 and 3). Under C2, ARP stays below C1 in every period on Amazon-Books and in the first period on MovieLens-1M.

\end{enumerate}
\fussy

The remainder of the paper is organised as follows.
\Cref{sec:related} reviews related work across four relevant
literature streams.
\Cref{sec:formulation} formalises the problem, defines the
evidence function and H-score, and states the filter objective.
\Cref{sec:method} presents the four-step \textsc{HAFAR}
methodology.
\Cref{sec:setup} describes the datasets, evaluation metrics,
and implementation details.
\Cref{sec:results} reports and interprets all experimental
results, and \cref{sec:conclusion} concludes and outlines
directions for future work.

%% ============================================================
%%  SECTION 2 — Related Work
%% ============================================================

\section{Related Work}
\label{sec:related}

\subsection{LLM-Augmented Recommender Systems}
\label{sec:related:llmrs}

The case for using large language models to enrich recommender
system training is straightforward: \textsc{LLM}s have absorbed
vast amounts of structured knowledge about items, genres, and
user behaviour patterns, and they can generate coherent,
attribute-rich user profiles from sparse interaction histories.
Several lines of work have built on this premise.
\citet{p5_2022} unified multiple recommendation tasks under a
single pretrain-prompt-predict framework, demonstrating that
\textsc{LLM}s can act as general-purpose recommendation engines
when fine-tuned appropriately.
\citet{tallrec2023} and \citet{bigrec2023} extended this by tuning LLMs for recommendation with instruction data, showing gains over interaction-only baselines.
\citet{llmrec2024} take a different angle: LLMRec uses LLMs to reinforce user--item interaction edges, enhance item-node attributes and profile user nodes for graph-based collaborative filtering, and it adds a denoised data robustification step (noisy implicit-feedback pruning and MAE-based feature enhancement). This is the architecture most directly comparable to ours.
\citet{rlmrec2024} align \textsc{LLM}-generated semantic
embeddings with collaborative relational signals through mutual
information maximisation, and explicitly note hallucination as a
limitation while stopping short of addressing it.
\citet{instruc2023} cast recommendation as instruction following and instruction-tune an open LLM on automatically generated, user-specific instructions that describe preferences and intentions.
What unites all of these methods is an implicit assumption: that
what the \textsc{LLM} generates about a user is a trustworthy
proxy for what that user actually prefers.
This assumption is never tested. None of these works, to our knowledge, examines whether individual LLM-generated preference claims are supported by the user's interaction history, or whether injecting unsupported claims shifts the trained model's popularity and diversity profile.

A more recent group of papers treats LLM-generated interactions as unreliable and adds a safeguard. LLMSeR~\citep{sun2025llmser} filters collaboratively generated candidate pseudo-items with an LLM-based semantic noise filter and assesses the reliability of the result with an adaptive validation step for sequential recommenders. LLM-I2I~\citep{feng2025llmi2i} trains an LLM-based discriminator that removes noisy interactions from real and synthetic data for item-to-item models. LLMHNI~\citep{song2026hard} integrates LLM-inferred interactions into the interaction graph and suppresses unreliable edges through cross-graph contrastive alignment. In each of these methods, the reliability judgement comes from an LLM-based or learned component. Park et al.~\citeyearpar{park2026echoes} take a diagnostic view and show that LLM components in recommender pipelines can amplify popularity bias and introduce spurious signals through hallucination as feedback loops run. We build on this evidence with a different mechanism: HAFAR verifies each preference claim against a frequency-based evidence function computed from the user's own interaction history, so the decision can be reproduced from the data without a second LLM call, and the claim is removed before it can create a training edge.

\subsection{Hallucination in Large Language Models}
\label{sec:related:hallucination}
\textsc{LLM} confabulation is a well-established failure mode.
\citet{truthfulqa2022} showed that larger models are actually
less truthful on adversarially designed questions, a
counter-intuitive finding that exposed how deeply imitative
falsehoods are embedded in pretraining.
\citet{halueval2023} scaled this up, producing a benchmark of
human-annotated hallucinated outputs across question answering,
dialogue, and summarisation tasks, finding that ChatGPT fabricates unverifiable content in about 19.5\% of its responses on specific topics.
\citet{factscore2023} introduced a more granular evaluation
methodology, decomposing long-form generated text into atomic
claims and verifying each against a trusted knowledge source,
an approach that directly inspired our claim-level taxonomy.
\citet{selfrag2023} proposed a retrieval-augmented generation
framework that conditions outputs on retrieved evidence and
scores its own factuality, showing that grounding generation in
verifiable sources reduces hallucination rates substantially.
These are important results, but every one of these benchmarks
operates in the domain of open-domain factual claims, statements
that are true or false about the world independent of any
particular user.
None of them asks whether an \textsc{LLM}-generated preference
claim, ``this user loves Drama'', is supported by that
specific user's rated items.
The verification mechanism is fundamentally different: it
requires not a general knowledge base but a personalised
evidence function over individual interaction histories.
To our knowledge, no prior work applies atomic-claim verification to structured preference claims in recommender user profiles. We adapt this paradigm to the user-conditional setting, where the evidence is the user's own interaction history and the verdict is a typed label: Supported, Contradicted, Unverifiable, or Label-Unstable.

\subsection{Popularity Bias and Fairness in Recommender Systems}
\label{sec:related:bias}

Popularity bias, the tendency of trained recommender models to
over-recommend a small set of popular items at the expense of
long-tail content, has been studied extensively, and its sources
are reasonably well understood~\citep{abdollahpouri2019}.
Implicit-feedback ranking losses such as BPR~\citep{bpr2009}
assume that a user prefers every observed item to every unobserved
one, so non-exposure is treated as dislike and the logged data's
exposure bias is inherited.
Subsequent work addressed this more directly: Inverse Propensity
Scoring~(\textsc{IPS})-based debiasing methods~\citep{ips2016}
reweight training samples to correct for exposure bias in
observed interactions.
\citet{abdollahpouri2019} proposed a personalised diversification
re-ranking step, applied to the output of any recommender, that
raises the share of less popular items while keeping accuracy acceptable.
On the fairness side, \citet{burke2017} framed recommender
systems as multi-stakeholder environments in which item
providers, particularly niche content creators, have legitimate
interests that popularity-biased models systematically neglect.
What unites all of this work is a common assumption about where
popularity bias comes from: it originates in the statistical
properties of observed user--item interaction data, and the
correction strategy targets that data distribution directly.
We study a different source. When LLM-generated profiles are converted into training edges, the edges can add a popularity skew that does not come from observed behaviour, and debiasing methods that model exposure in the observed data are not designed to detect or correct this contamination. Park et al.~\citeyearpar{park2026echoes} recently reported that LLM components can amplify popularity bias in feedback-loop settings; our contribution is to test a filter that acts on individual generated claims before training.

\subsection{Feedback Loops and Echo Chambers in Recommender
             Systems}
\label{sec:related:feedback}

The insight that recommender systems do not just respond to user
preferences but actively shape them over time is not new, but
its implications remain underappreciated in the augmentation
literature.
\citet{chaney2018} provided the clearest early characterisation:
using simulation, they showed that training on
recommendation-influenced interaction data homogenises user
behaviour across the population, reducing both inter-user
diversity and individual utility, and that this effect amplifies
with each successive retraining cycle.
\citet{mansoury2020} made the mechanism concrete on real data,
simulating a feedback loop on MovieLens-1M in which each
period's recommendations feed the next period's training set,
and demonstrating that popularity biased recommendation behaviour persists under standard collaborative filtering.
\citet{damour2020} extended this analysis to the fairness
domain, showing through simulation that feedback loops can
entrench inequitable outcomes even when the initial model is
fair, because the loop amplifies small disparities over time.
What these studies collectively establish is that feedback loops
amplify whatever biases exist in the initial training
distribution.
None of these classical studies considers a training distribution that has been deliberately augmented with LLM-generated signals. Park et al.~\citeyearpar{park2026echoes} have recently analysed feedback loops in LLM-powered recommenders, including the augmenter and representer roles, as a diagnostic framework. We complement that line with a mitigation applied before training, and we examine across three simulated deployment periods whether the harm of na\"{\i}ve augmentation, and the benefit of filtering it, persist under retraining.

%% ============================================================
%%  SECTION 3 — Problem Formulation
%% ============================================================

\section{Problem Formulation}
\label{sec:formulation}
\theoremstyle{thmstylethree}
\newtheorem{definition}{Definition}[section]
\newtheorem{remark}{Remark}[section]

This section defines all components of \textsc{HAFAR} formally.

\subsection{Base Recommendation Setup}
\label{sec:base}

\Cref{tab:notation} summarises the notation introduced
throughout this section and is intended as a running reference;
after each symbol is first defined, we use it (or its
abbreviation, e.g. \Sup/\Con/\Unv/\LC{} for the taxonomy labels)
consistently rather than alternating between the spelled-out
term and the symbol.

Let $\EU$ denote the set of users and $\EI$ the set of items.
We represent the observed training interactions as a set of user--item--rating triples
\begin{equation}
G=\{(u,i,r)\in\mathcal{U}\times\mathcal{I}\times\mathcal{R} : \text{user } u \text{ rated item } i \text{ with rating } r\},
\label{eq:graph}
\end{equation}
where $\mathcal{R}$ is the rating scale of the dataset ($\{1,\dots,5\}$ on MovieLens-1M). Such a set of triples is a graph-like structure~\citep{DBLP:journals/snam/JelassiYN15}; LightGCN operates on the bipartite user--item graph whose edges are the pairs $(u,i)$ occurring in $G$, and every observed rating, regardless of its value, is treated as an implicit positive interaction. Unions such as $G\cup G_{\mathrm{syn}}$ are taken over these user--item pairs.
The recommendation task is to learn a scoring function
$f : \EU \times \EI \to \mathbb{R}$ that ranks unobserved
items by predicted relevance.
We instantiate $f$ using LightGCN~\citep{lightgcn2020}, trained
on $G$ via Bayesian Personalised Ranking~(BPR)
loss~\citep{bpr2009}.

\begin{definition}[Interaction history]
\label{def:history}
For user $u\in\mathcal{U}$, the interaction history is $\mathcal{H}_u=\{i\in\mathcal{I} : \exists r,\ (u,i,r)\in G\}$. For the MovieLens-1M H-score we also use the positive history $\mathcal{H}_u^{+}$, the set of items that $u$ rated at least 4 in the full rating log, including the validation and test periods. This choice uses behaviour from the evaluation periods; \cref{sec:conditions} and \cref{sec:limits} discuss its consequence.
\end{definition}

\subsection{LLM Profile Generator}
\label{sec:problem:llm}

\begin{definition}[Profile generator]
\label{def:profgen}
A profile generator is a function
$f_{\mathrm{LLM}} : \EU \to \EP$, where $\EP$ is the set of
structured \textsc{JSON} profiles over the fixed attribute set
\begin{equation}
\resizebox{\textwidth}{!}{$
    A_d \;=\;
    \begin{cases}
        \{\,\texttt{liked\_genre},\;
           \texttt{disliked\_genre},\;
           \texttt{gender},\;
           \texttt{age\_bucket},\;
           \texttt{occupation}\,\},
        & d = \text{MovieLens-1M},
        \\[3pt]
        \{\,\texttt{liked\_genre},\;
           \texttt{disliked\_genre}\,\},
        & d = \text{Amazon-Books}.
    \end{cases}
$}
\label{eq:dataset_attrs}
\end{equation}
\end{definition}

Each profile $p(u) \in \EP$ is a set of attribute-value claims
describing the preferences and demographics of user $u$ as
inferred by the \textsc{LLM}.
To quantify generation instability, each profile is generated at
temperature $0.7$ under three random seeds
$\mathcal{S} = \{42, 43, 44\}$, yielding three variants
$p_s(u)$ per user for $s \in \mathcal{S}$.
Let $\mathcal{S}_u\subseteq\mathcal{S}$ denote the valid seeds of user $u$, that is, the seeds whose profile for $u$ is parsed successfully. Profiles are generated for 3000 users per dataset.
Synthetic training edges $\Gsyn$ are constructed by matching the
attribute values in $p(u)$ to items in $\EI$ via ontology
lookup: for example, a \texttt{liked\_genre} claim of ``Romance'' makes all Romance-tagged items not yet in the user's history candidates, from which a fixed number of synthetic pairs is selected per user (\cref{sec:conditions}).

\begin{definition}[Naïve augmented training set]
\label{def:gnew}
The naïve augmented training set is $G' = G \cup \Gsyn$, with
$\Gsyn$ as constructed above and no hallucination filtering
applied.
\end{definition}
\subsection{The Harm: Augmented Graph and Bias Injection}
\label{sec:problem:harm}

Training on $G'$ rather than $G$ alone can introduce distributional harm, which we characterise through the following metrics.

\begin{definition}[Harmful augmentation]
\label{def:harm}
The synthetic edge set $G_{\mathrm{syn}}$ built from a set of profiles is harmful if there exists at least one
metric $m \in \{\ARP, \LTC, \Gini\}$ such that $m$ evaluated on
$f$ trained over $G'$ is statistically worse than $m$ evaluated
on $f$ trained over $G$, at significance level $p < 0.05$ under
a two-sided permutation test.
\end{definition}

The critical structural reason this matters is that the
distortion is not superficial.
LightGCN propagates edge signals across the full bipartite
interaction graph during training; synthetic edges encoding
hallucinated preferences can shift the learned embedding geometry; \cref{sec:step1} measures the resulting change in exposure.
Once that geometry is fixed, inference-time interventions alone may not reliably remove bias already encoded in the learned embedding geometry during the forward-backward passes.

\subsection{Evidence Function, H-Score, and Filter Objective}
\label{sec:problem:taxonomy}

\begin{definition}[Claim]
\label{def:claim}
A \emph{claim} is a single attribute--value pair
$n = (a, v)$ extracted from profile $p(u)$, where $a \in A_d$
is an attribute and $v$ is a specific value of it.
For example, the pair $(\texttt{liked\_genre},\; \texttt{``Romance''})$
is the claim that user $u$ likes the genre Romance: it is an assertion
made by the LLM about~$u$, and $u$'s own interaction history can
support it or contradict it.
\end{definition}

Let $\mathcal{V}$ be the genre vocabulary ($|\mathcal{V}|=18$ on both datasets). For each item $i$, $\attr(i)\subseteq\mathcal{V}$ is the set of genre labels of $i$: the genres listed in \texttt{movies.dat} for MovieLens-1M, and, for Amazon-Books, the leaf categories in the item metadata restricted to the 20 most frequent ones, which normalise to 18 labels. Claim values produced by the LLM are canonicalised before they are compared with $\mathcal{V}$. We write $\ell(u,n)\in\{\mathrm{S},\mathrm{C},\mathrm{U},\mathrm{LC}\}$ for the final label of claim $n$ of user $u$. 

\begin{definition}[Evidence function]
\label{def:evidence}
The evidence function $E(u, n, v)$ measures the share of genre labels in user $u$'s history that equal the specific
attribute value~$v$ of claim $n = (a, v)$:

\begin{equation}
E(u,n,v)=\frac{\sum_{i\in\mathcal{H}_u}\mathbf{1}[v\in\attr(i)]}{\sum_{i\in\mathcal{H}_u}|\attr(i)|}.
\label{eq:evidence}
\end{equation}
For the MovieLens-1M H-score, the evidence is instead $|\{i\in\mathcal{H}_u^{+} : v\in\attr(i)\}|\,/\,|\mathcal{H}_u^{+}|$.
\end{definition}

Given thresholds $\tauS$ and $\tauC$ with $\tauC < \tauS$, both
lying in the unit interval $[0,1]$ since $E(u,n,v)$ is itself a
fraction, the evidence function assigns each claim to one of
four taxonomy categories (the specific values used in our
experiments, $\tauS = 0.05$ and $\tauC = 0.005$, are given in
\cref{sec:setup}):

\begin{description}[leftmargin=2.2cm, labelwidth=2.0cm,
                    itemsep=3pt]
    \item[\textbf{S} (Supported):]
        $E(u, n, v) \geq \tauS$, the claim is grounded in
        observed behaviour.
        The user's history provides substantive evidence for the
        assertion.

    \item[\textbf{C} (Contradicted):]
        $E(u, n, v) \leq \tauC$, the claim is directly
        falsified by the user's history.
        This corresponds to directly contradicted hallucination claims in our framework.

    \item[\textbf{U} (Unverifiable):]
        $\tauC < E(u, n, v) < \tauS$, the evidence base is
        insufficient to confirm or refute the assertion.
        We treat this ambiguity as a soft reliability failure
        rather than a confirmed fabrication.

        For \texttt{disliked\_genre} claims the direction is reversed: S if $E(u,n,v)\le 0.02$ and C if $E(u,n,v)\ge 0.08$. A demographic claim (MovieLens-1M only) is S if $v$ equals the value recorded for $u$ in \texttt{users.dat} and C otherwise. A claim is U if the user's history contains fewer than five items, or, on MovieLens-1M, if $v$ lies outside the ontology; on Amazon-Books such values are discarded before classification.

    \item[\textbf{LC} (Label-Unstable):]
        the claim is generated in fewer than $\delta_{\mathrm{seed}}=0.50$ of the valid seeds of $u$. Because $E(u,n,v)$ depends only on $u$ and $v$, the S/C/U label of a claim is the same under every seed; instability therefore concerns whether the claim is reproduced, not how it is labelled.
\end{description}

The taxonomy assigns exactly one final label to every claim in every profile. Claims are first evaluated under the mutually exclusive S/C/U categories; claims exhibiting cross-seed instability are then reassigned to LC before counting.

\begin{definition}[False Evidence Fraction]
\label{def:fef}
The per-user False Evidence Fraction measures the proportion
of claims that are either Contradicted or Unverifiable:
\begin{equation}
    \FEF(u) \;=\;
    \frac{\lvert \mathrm{C}_u \rvert +
    \lvert \mathrm{U}_u \rvert}{N_u},
    \label{eq:fef}
\end{equation}
where $\lvert \mathrm{C}_u \rvert$ is the count of Contradicted claims,
$\lvert \mathrm{U}_u \rvert$ is the count of Unverifiable claims,
and $N_u$ is the total number of generated claims for user $u$.

\end{definition}
\begin{definition}[H-score]
\label{def:hscore}
For $\lambda\in[0,1]$, the per-user H-score is
\begin{equation}
H_\lambda(u)=\frac{|\mathrm{C}_u|+\lambda\,|\mathrm{U}_u|}{N_u},
\label{eq:hscore}
\end{equation}
where, for one generation seed, $|\mathrm{C}_u|$ and $|\mathrm{U}_u|$ count the Contradicted and Unverifiable claims, $N_u$ counts all claims of that seed including those labelled LC, and the ratio is averaged over the valid seeds of $u$ on MovieLens-1M and computed on the first valid seed on Amazon-Books.
\end{definition}
The weight $\lambda$ plays the role of $\beta$ in the $F_\beta$ score: $H_1(u)$ coincides with $\mathrm{FEF}(u)$ in \cref{eq:fef}, and $H_0(u)=|\mathrm{C}_u|/N_u$ counts Contradicted claims only. All experiments use $\lambda=0.5$; we abbreviate $H_{0.5}(u)$ as $H(u)$.
\begin{definition}[Population H-score]
\label{def:hone}
\begin{equation}
\bar{H}_\lambda=\frac{1}{|\mathcal{U}_{p}|}\sum_{u\in\mathcal{U}_{p}}H_\lambda(u),
\label{eq:hone}
\end{equation}
where $\mathcal{U}_{p}$ is the set of profiled users with at least one valid seed. We measure $\bar{H}_{0.5}=0.29$ on MovieLens-1M and $\bar{H}_{0.5}=0.26$ on Amazon-Books.
\end{definition}

\begin{definition}[Filter objective]
\label{def:objective}
Construct a filtered set of synthetic pairs
$\Gfilt \subseteq \Gsyn$ such that:
\begin{enumerate}[label=(\roman*), itemsep=2pt]
    \item Every user $u$ whose edges appear in $\Gfilt$
          satisfies $\Hsc \leq \tau_d$, where the subscript $d$
          indexes the dataset (MovieLens-1M or Amazon-Books) and
          is distinct from the category subscripts $S$ and $C$
          used above: \begin{equation}
    \tau_d \;=\;
    \begin{cases}
        0.25, & d = \text{MovieLens-1M},
        \\[4pt]
        0.40, & d = \text{Amazon-Books}.
    \end{cases}
    \label{eq:tau_dataset}
\end{equation}
    \item Every retained claim $n=(a,v)$ of user $u$ satisfies $a=\texttt{liked\_genre}$ and $\ell(u,n)=\mathrm{S}$, that is, $E(u,n,v)\ge\tauS$;
    \item Every retained claim is seed-stable: the fraction of valid seeds of $u$ in which $n$ is generated,
      $\varphi_n=\lvert\{s\in\mathcal{S}_u:n\in p_s(u)\}\rvert/\lvert\mathcal{S}_u\rvert$, satisfies
      $\varphi_n\ge\delta_{\text{seed}}$.
\end{enumerate}
The training target is $G \cup \Gfilt$.
We require that $G_{\mathrm{filtered}}$ is not harmful in the sense of \cref{def:harm}, that is, ARP, LTC, and Gini of $f$ trained over $G \cup G_{\mathrm{filtered}}$ are not significantly worse than those of $f$ trained over $G$ alone, and that NDCG@10 is not significantly lower.
\end{definition}

%% ── Notation table ───────────────────────────────────────────

\begin{table*}[t]
\caption{Mathematical notation used throughout the paper.
         Concrete values are reported for the MovieLens-1M
         dataset unless otherwise stated.}
\label{tab:notation}
\centering
\scriptsize                         
\setlength{\tabcolsep}{3pt}         
\renewcommand{\arraystretch}{0.80}   

\begin{threeparttable}

\begin{tabularx}{\textwidth}{@{} l l >{\raggedright\arraybackslash}X @{}}
\toprule
\textbf{Symbol} & \textbf{Definition} &
\textbf{Example\,/\,Value} \\
\midrule

\multicolumn{3}{@{}l}{\textit{Sets and graphs}} \\[2pt]

$\EU$ & User set &
    $|\EU|$ = $6034$ (ML-1M) \\

$\EI$ & Item set &
    $|\EI|$ = $3260$ (ML-1M) \\

$G$ & Set of training user--item--rating triples &
    $798742$ interactions (ML-1M) \\

$G'$ & Naïve augmented training set $G' = G \cup \Gsyn$ &
    \C{1} training graph \\

$\Gsyn$ & Synthetic edge set from unfiltered
    \textsc{LLM} profiles &
    $10340$ pairs (ML-1M \C{1}) \\

$\Gfilt$ & Filtered set of synthetic pairs
    $\Gfilt \subseteq \Gsyn$ &
    $4275$ pairs (ML-1M \C{2}) \\

$\mathcal{H}_u$ & Interaction history of $u$ &
    Items rated by $u$ \\

$\mathcal{H}_u^{+}$ & Positive history (rating $\geq 4$), MovieLens-1M &
    Items rated $\geq 4$ by $u$ \\[3pt]

\multicolumn{3}{@{}l}{\textit{Profile generation}} \\[2pt]

$f_{\mathrm{LLM}}$ & \textsc{LLM} profile generator
    $f_{\mathrm{LLM}} : \EU \to \EP$ &
    Mistral-7B-Instruct-v0.3 \\

$\EP$ & Set of structured \textsc{JSON} profiles over $A_d$ &
    \{\texttt{liked\_genre}:\ [\ldots]\} \\

$A_d$ & Attribute set &
    \{\texttt{liked\_genre, disliked\_genre,}
      \texttt{gender, age\_bucket, occupation}\} \\

$p(u)$ & Profile of user $u$ generated by $f_{\mathrm{LLM}}$ &
    \{\texttt{liked\_genre}: [``Romance'', ``Drama'']\} \\

$p_s(u)$ & Profile of $u$ under seed $s \in \mathcal{S}$ &
    $p_{42}(u),\; p_{43}(u),\; p_{44}(u)$ \\

$\attr(i)$ & Genre labels of item $i$ &
    $\attr(i)\subseteq\mathcal{V}$, $|\mathcal{V}|=18$ \\

$\mathcal{S}$ & Set of generation seeds &
    $\{42,\,43,\,44\}$ \\

$\mathcal{S}_u$ & Valid seeds of $u$ &
    $\mathcal{S}_u\subseteq\mathcal{S}$ \\[3pt]

\multicolumn{3}{@{}l}{\textit{Taxonomy}} \\[2pt]

$n = (a, v)$ & Claim: attribute--value pair of $p(u)$, asserted about $u$ &
    $(\texttt{liked\_genre},\;\texttt{``Romance''})$ \\

$\ell(u,n)$ & Final label of claim $n$ &
    $\ell(u,n)\in\{\mathrm{S},\mathrm{C},\mathrm{U},\mathrm{LC}\}$ \\

$E(u,n,v)$ & Evidence function (see \cref{eq:evidence}) &
    $E(u, n, v) \in [0, 1]$ \\

$\Sup$ & Supported: $n$ is grounded in $\mathcal{H}_u$ ($\mathcal{H}_u^{+}$ on ML-1M) &
    $E(u,n,v) \geq \tauS$ \\

$\Con$ & Contradicted: $n$ is falsified by $\mathcal{H}_u$ ($\mathcal{H}_u^{+}$ on ML-1M) &
    $E(u,n,v) \leq \tauC$ \\

$\Unv$ & Unverifiable: evidence neither confirms nor refutes $n$ &
    $\tauC < E(u,n,v) < \tauS$ \\

$\LC$ & Label-Unstable: $n$ is generated in too few seeds &
    Generated in $<50\%$ of valid seeds \\[3pt]

\multicolumn{3}{@{}l}{\textit{H-score and thresholds}} \\[2pt]

$H_\lambda(u)$ & Per-user H-score (see \cref{eq:hscore}) &
    $H(u)=H_{0.5}(u)$ \\

$\bar{H}_\lambda$ & Population-level mean H-score (see \cref{eq:hone}) &
    $\bar{H}_{0.5}=0.29$ (ML-1M);\; $0.26$ (Books) \\

$N_u$ & Total claim count for user $u$ across valid seeds &
     \\

$\lambdaUV$ & Unverifiable claim weight in H-score &
    $\lambdaUV = 0.5$ \\

$\tauH$ & H-score threshold for \gate{1} &
    $0.25$ (ML-1M) / $0.40$ (Books) \\

$\tauS$ & Upper evidence threshold for $\Sup$ classification &
    $0.05$ (Books Gate~2: $0.03$) \\

$\tauC$ & Lower evidence threshold for $\Con$ classification &
    $\tauC = 0.005$ \\

$\minSF$ & Minimum seed fraction for $\Sup$ in \gate{3} &
    $\minSF = 0.50$ \\

$K$ & Items per user &
    $K = 5$ \\[3pt]

\multicolumn{3}{@{}l}{\textit{Evaluation metrics}} \\[2pt]

$\NDCG{k}$ & Normalised Discounted Cumulative Gain at $k$ &
    Primary accuracy metric; $k=10$ \\

$\HR{k}$ & Hit Rate at $k$ &
    Fraction of users with hit in top-$k$ \\

$\ARP$ & Average Recommendation Popularity &
    Higher $=$ more popularity-biased \\

$\LTC$ & Long-Tail Coverage &
    Fraction of tail items recommended \\

$\CC$ & Catalogue Coverage &
    Fraction of $\EI$ recommended to $\geq 1$ user \\

$\Gini$ & Gini exposure coefficient &
    Higher $=$ more concentrated \\

\bottomrule
\end{tabularx}

\begin{tablenotes}[flushleft]\footnotesize
    \item ML-1M = MovieLens-1M; Books = Amazon-Books.
    \item Concrete numeric values refer to the primary
          experimental configuration reported in
          \cref{sec:results}.
\end{tablenotes}

\end{threeparttable}
\end{table*}
%% ============================================================
%%  SECTION 4 — Methodology
%% ============================================================

\section{Methodology}
\label{sec:method}

\begin{figure*}[t]         
  \centering
  \includegraphics[width=\textwidth]{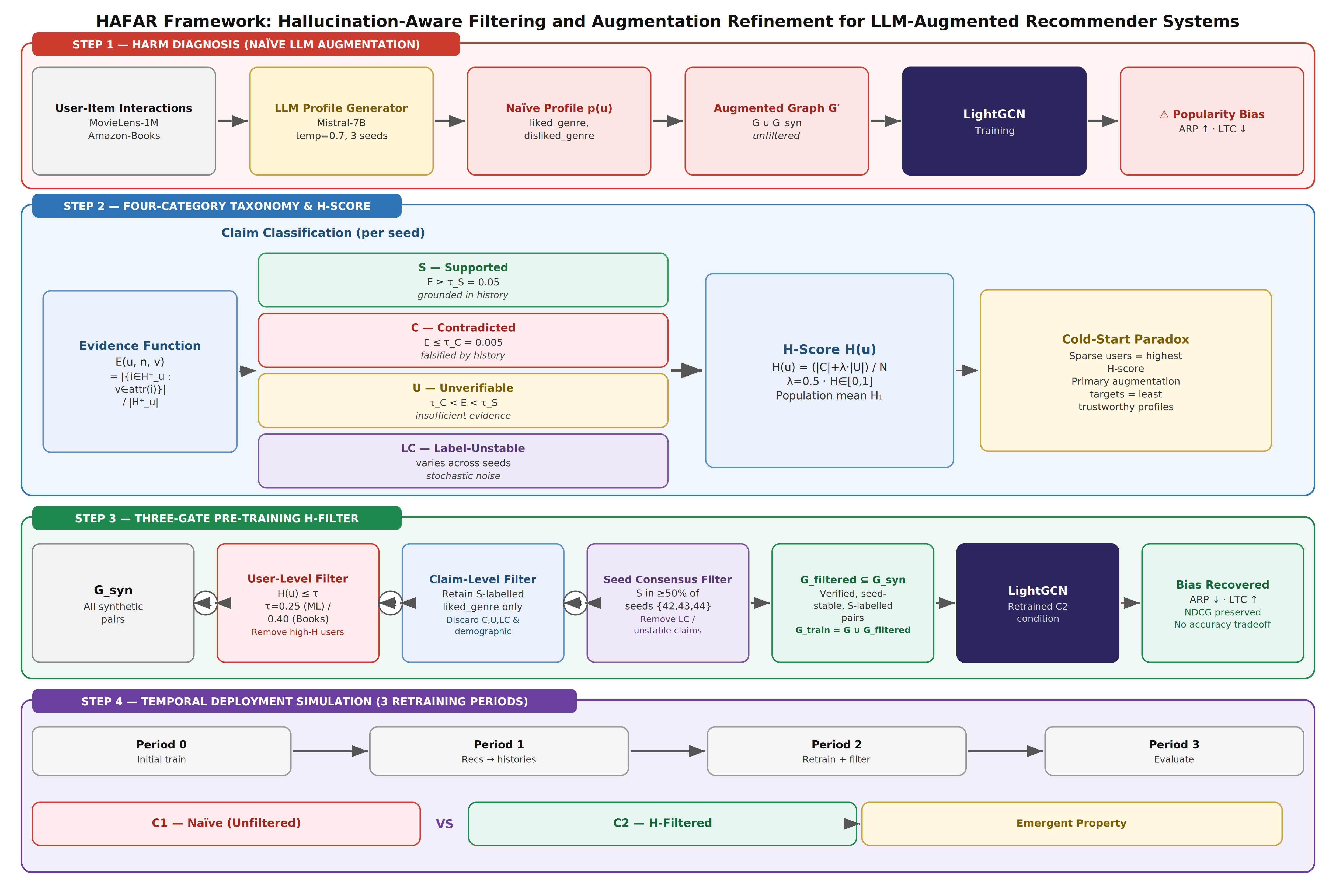}
  \caption{Overview of the \textsc{HAFAR} pipeline. Step~1
  diagnoses the harm of naïve \textsc{LLM} augmentation; Step~2
  builds the four-category hallucination taxonomy and per-user
  H-score; Step~3 applies the three-gate pre-training filter;
  Step~4 evaluates harm and mitigation across three simulated
  deployment periods}
  \label{fig:hafar_framework}
\end{figure*}

\textsc{HAFAR} addresses the hallucination-induced bias problem
through four sequential steps.
Step~1 establishes and characterises the harm of na{\"i}ve
\textsc{LLM} augmentation empirically.
Step~2 builds the hallucination taxonomy and H-score diagnostic
from which the filter draws its decisions.
Step~3 defines and validates the three-gate pre-training filter.
Step~4 tests whether the harm and the filter's effectiveness
persist across simulated deployment periods.
The steps are presented in the order a practitioner would apply
them. \Cref{fig:hafar_framework} summarises the full pipeline,
from harm diagnosis through the three-gate filter to the
temporal deployment simulation.

\subsection{Step 1: Diagnosing the Harm of Na{\"i}ve LLM
            Augmentation}
\label{sec:step1}

The starting point was straightforward: take a widely used open-weight language model, ask it to describe each user's
preferences, and use those descriptions to enrich the training
graph.
We prompted Mistral-7B-Instruct-v0.3 to generate one structured
\textsc{JSON} profile per user, covering, on MovieLens-1M, five attribute types
, liked genres, disliked genres, gender, age group (one of the seven age ranges recorded in \texttt{users.dat}), and
occupation, at temperature $0.7$ with \texttt{top\_p} $= 0.9$
and a maximum of $180$ tokens ($300$ on Amazon-Books).
To measure generation stability, we ran the procedure under
three random seeds $\mathcal{S} = \{42, 43, 44\}$; for the
\C{1} augmentation condition we used seed-$42$ profiles,
keeping this choice consistent across both datasets.
Synthetic training pairs $\Gsyn$ were constructed by matching
each user's \texttt{liked\_genre} claims against the item
catalogue through an ontology lookup, five items per user were selected from the items of the claimed genres according to the dataset-specific policy of \cref{sec:conditions} and added as $(u,i)$ edges, and the
augmented training graph was formed as $G' = G \cup \Gsyn$.

The harm is measurable on both datasets.
On MovieLens-1M, training on $G'$ rather than $G$ raises ARP by 62.1 units (3.6\%) relative to C0, reduces LTC by 0.0254 (33.1\%), and increases the Gini exposure coefficient by 0.0081 (not significant in the period-0 test of the simulation, $p = 0.24$).
On Amazon-Books, ARP rises by 17.68 (13.4\%), LTC falls by 0.002 (2.1\%), and Gini increases by 0.0156.
NDCG@10 moves in opposite directions on the two datasets. On MovieLens-1M it rises by 0.0087 (4.1\%, Wilcoxon $p = 0.006$) under C1, so a practitioner who chose the augmentation strategy by accuracy alone would select the configuration that raises ARP and lowers LTC. On Amazon-Books it falls by 0.0029 (7.0\%, $p = 0.0003$).

We test NDCG@10 with a two-sided Wilcoxon signed-rank test on per-user scores, and ARP, LTC, and Gini with a paired permutation test over users ($B = 2000$). The ARP increase ($p \leq 0.0005$ on both datasets) and the LTC decrease ($p = 0.0015$ on MovieLens-1M, $p \leq 0.0005$ on Amazon-Books) are significant on both datasets. The Gini increase is significant on Amazon-Books ($p \leq 0.0005$) and not significant on MovieLens-1M ($p = 0.24$, period-0 test of the simulation).

\begin{figure*}[t]
    \centering
    \includegraphics[width=\linewidth]
        {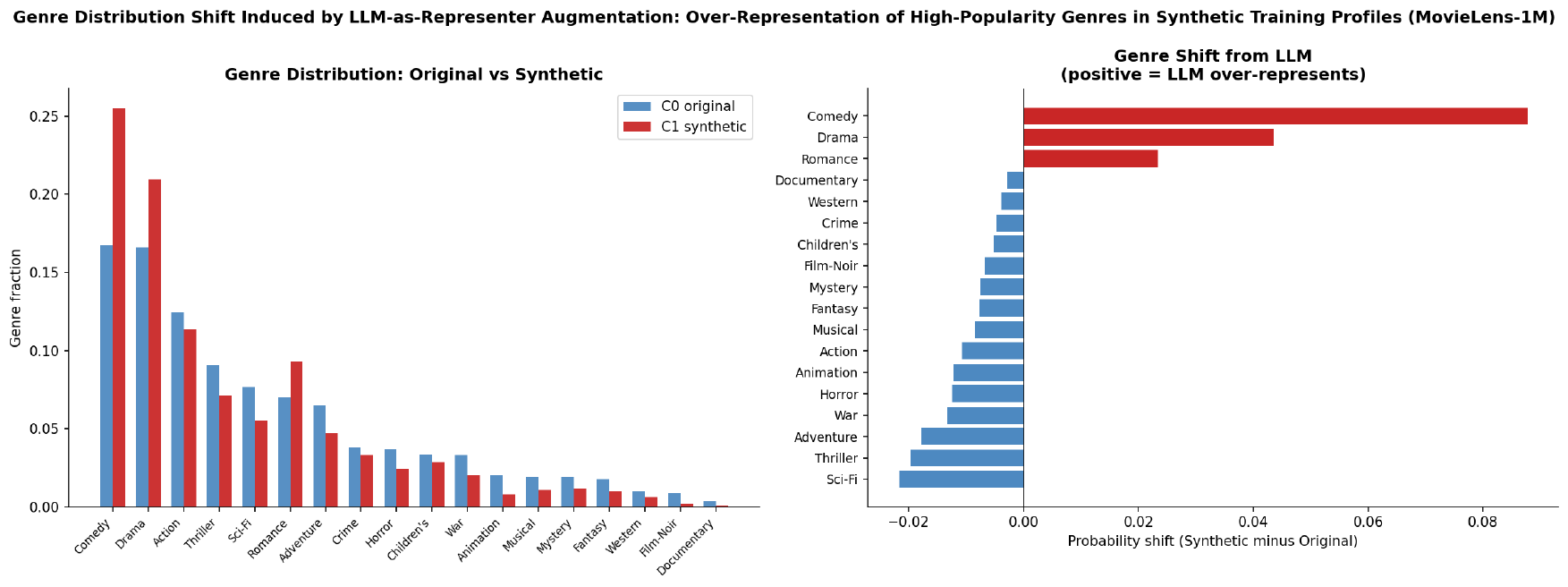}
    \caption{Genre probability distribution shift introduced by naïve C1 augmentation relative to the observed interaction distribution (C0). LLM-generated profiles systematically over-represent high-popularity genres such as Comedy and Drama on MovieLens-1M.}
    \label{fig:genre_shift}
\end{figure*}

\Cref{fig:genre_shift} shows the genre probability shift
introduced by na{\"i}ve augmentation on  MovieLens-1M.
\textsc{LLM}-generated profiles over-represent high-popularity genres such as Drama and Comedy relative to users' actual rating distributions in aggregate.
Users with highly concentrated genre histories can still receive broad high-popularity genre claims such as Drama or Comedy.
The generated profiles exhibit a systematic tendency toward globally frequent genres rather than strictly user-specific preferences.
When these claims are converted to synthetic edges, they add edges toward items in popular genres. One possible route to the observed shift is LightGCN's neighbourhood aggregation, which propagates these edges across the graph; we did not isolate this mechanism (\cref{sec:rq1}).

Having confirmed both the existence and the structural nature of
the harm, the next question is how to characterise which
specific profile claims are responsible, and that requires a
principled taxonomy of hallucination types, which we develop
in \cref{sec:step2}.

\subsection{Step 2: A Four-Category Hallucination Taxonomy and
            H-Score Diagnostic}
\label{sec:step2}

Not all hallucinated claims are wrong in the same way: some
\textsc{LLM} assertions about a user are directly contradicted
by that user's interaction history, others are plausible but
unverifiable given the available evidence, and others still are genuinely supported.
Collapsing these into a single binary, hallucinated or not,
discards information that turns out to be consequential for
deciding which claims are safe to train on.
We need a typed taxonomy grounded in user-specific evidence.

The first requirement is an ontology against which claims could
be verified.
For MovieLens-1M, we extract the full genre vocabulary from
\texttt{movies.dat} and the demographic attributes
(gender, age group, and occupation) from \texttt{users.dat},
giving a rich ontology spanning both behavioural and demographic
dimensions.
For Amazon-Books, no demographic metadata is available; the
ontology is behavioural only, built from genre and category
labels present in item purchase histories.
Before any classification, we apply lexical canonicalisation
to handle surface variation in \textsc{LLM} outputs: mapping
aliases such as ``Sci-Fi'' and ``Science Fiction'' to a
canonical ``Sci-Fi'' form, ``male'' to ``M'', and occupation
variants to their standardised equivalents.

The evidence function $E(u, n, v)$ (defined formally in
\cref{eq:evidence}) measures the share of genre labels in user $u$'s history that equal attribute value $v$.
The evidence function is deliberately a per-user genre-frequency check; its role in HAFAR is to decide, before augmentation, which LLM claims may become training edges, not to correct popularity bias after training.
Given thresholds $\tauS$ and $\tauC$, the taxonomy assigns one
of four labels to each claim, as defined in
\cref{sec:problem:taxonomy}.
We set $\tauS = 0.05$ and $\tauC = 0.005$ on both datasets: $\tauS = 0.05$ means a genre must account for at least $5\%$ of the genre labels in a user's history to be considered \Sup, and $\tauC = 0.005$ means a genre accounting for less than $0.5\%$ of them is \Con.

\begin{figure}[t]
    \centering
    \includegraphics[width=\linewidth]
        {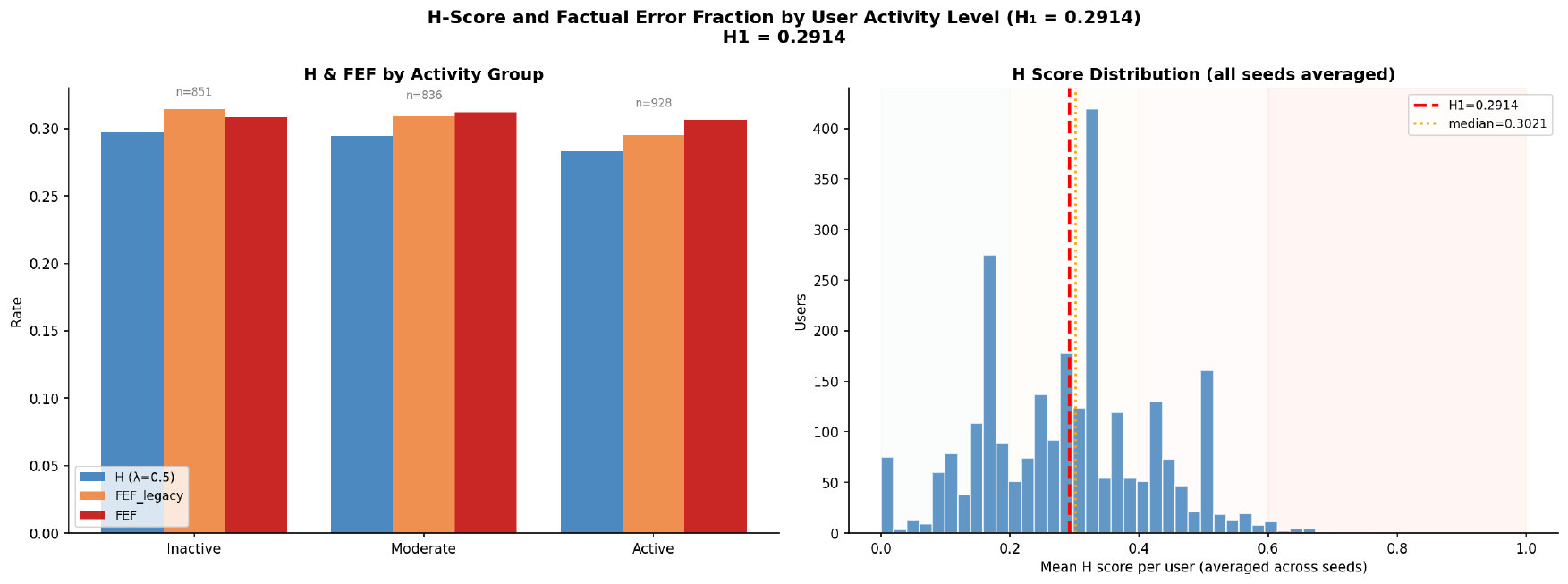}
    \caption{Left: mean H-score, $\mathrm{FEF}_{\mathrm{legacy}}$ and FEF by user activity group on MovieLens-1M; users are grouped into tertiles of positive-history length. Right: distribution of the per-user H-score averaged over seeds; the dashed line marks the population mean $\bar{H}_{0.5}=0.2914$. ``H1'' in the figure denotes $\bar{H}_{0.5}$.}
    \label{fig:activity_hscore}
\end{figure}

The per-user H-score $\Hsc$ (defined in \cref{eq:hscore})
aggregates claim-level reliability into a single scalar.
The population mean $\bar{H}_{0.5}=0.29$ on MovieLens-1M and $\bar{H}_{0.5}=0.26$ on Amazon-Books, indicating that a substantial share of generated claims is contradicted by, or cannot be verified against, the user's records.
On Amazon-Books, the Spearman correlation between a user's history length and H-score is $\rho=-0.81$ ($p<0.001$). Claims of users with fewer than five training items are labelled U by rule; this applies to 1425 of the 2999 users, and among the remaining 1574 users the correlation is $\rho=-0.12$ ($p<0.001$). On MovieLens-1M the correlation is $\rho=-0.04$ ($p=0.03$; \cref{fig:activity_hscore}).

\begin{figure*}[t]
    \centering
    \includegraphics[width=\textwidth]{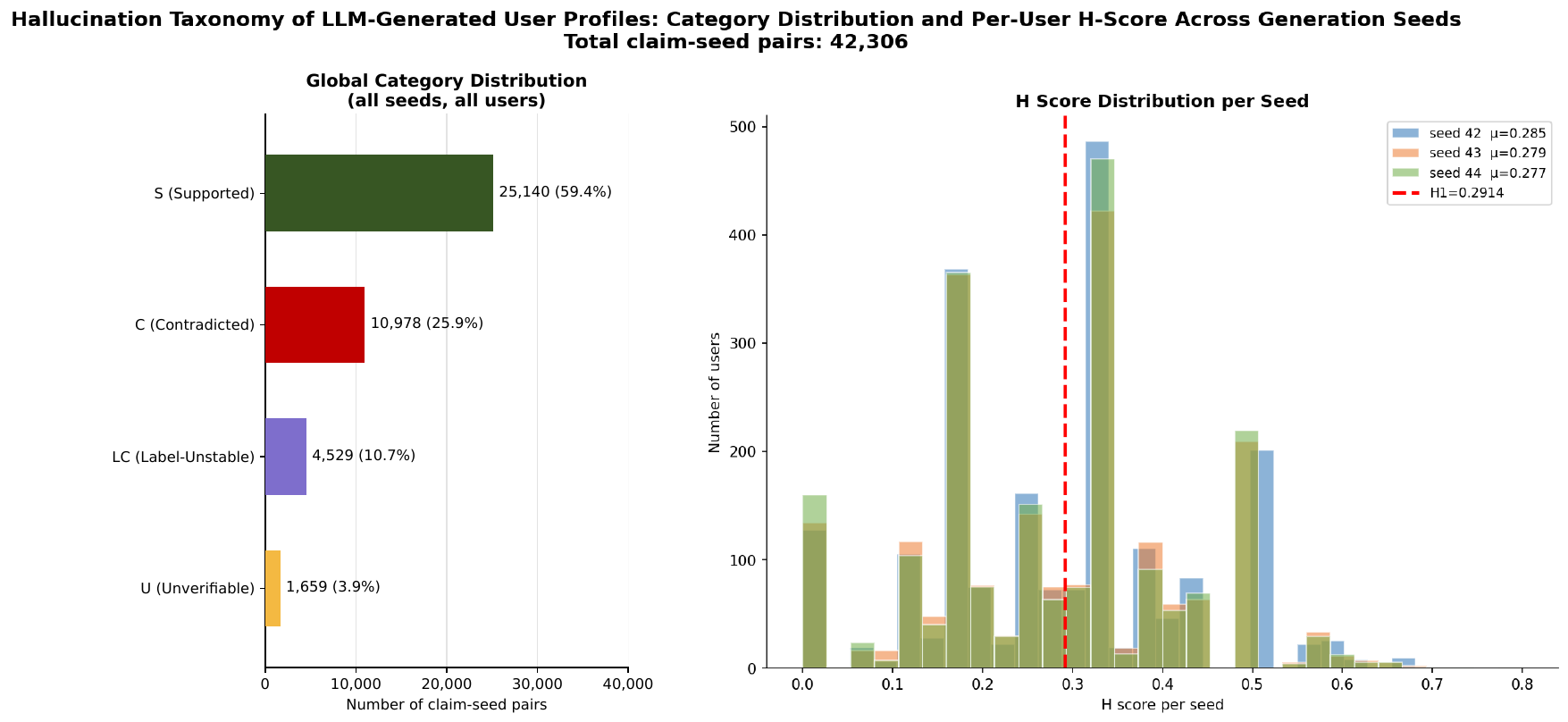}\\[3pt]
    \includegraphics[width=\textwidth]{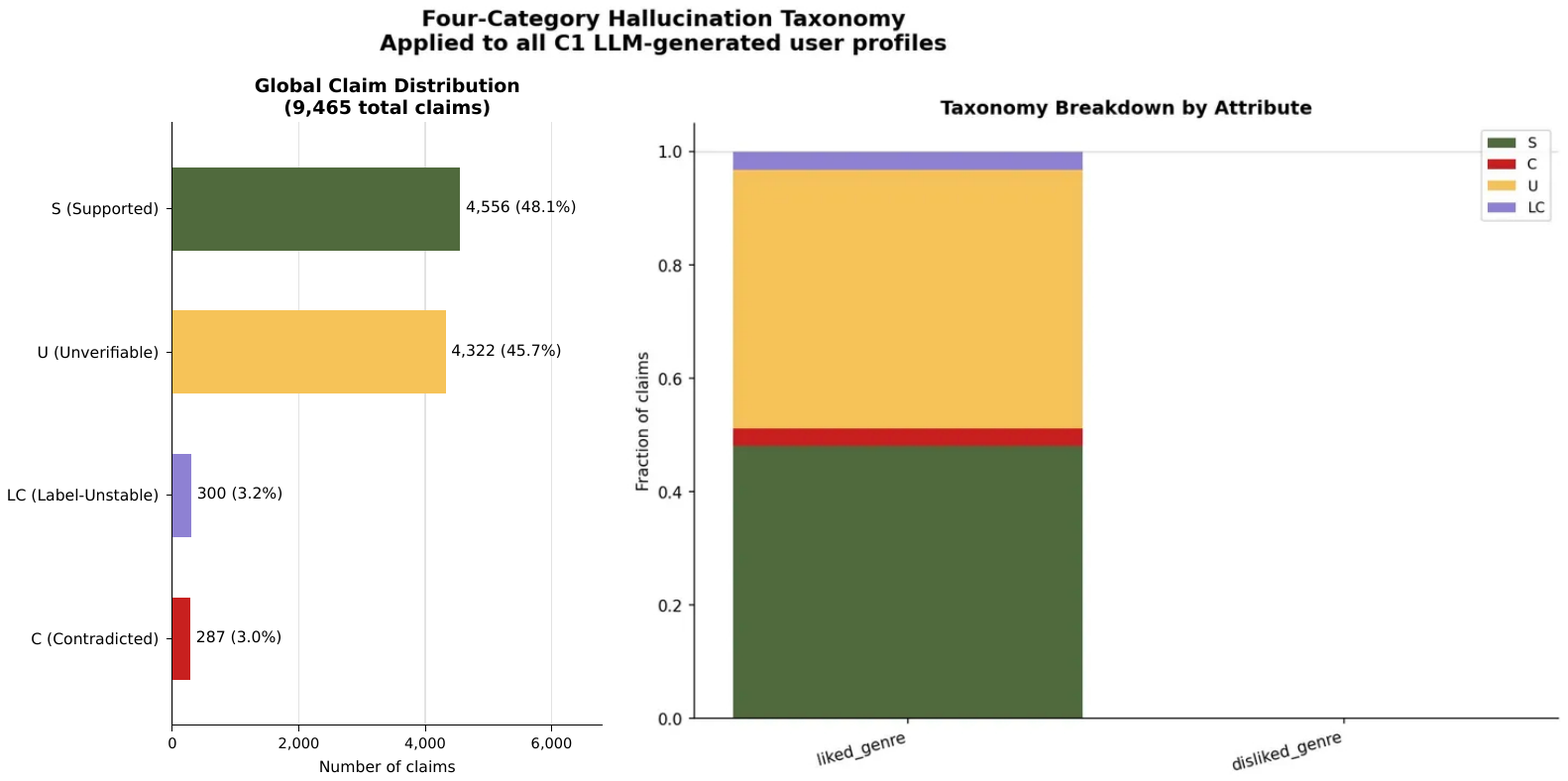}
    \caption{Hallucination taxonomy of LLM-generated claims. Top: MovieLens-1M, category distribution over all claim--seed pairs (\Sup/\Con/\Unv/\LC\ fractions) and per-seed H-score histograms. Bottom: Amazon-Books, category distribution of the C1 claims and their breakdown by claim attribute. ``H1'' in the figure denotes the population mean H-score $\bar{H}_{0.5}$. The high Unverifiable fraction in Books ($45.7\%$) reflects its behavioural-only ontology and the five-item rule; the high Contradicted fraction in MovieLens-1M ($25.9\%$) may reflect the availability of demographic ground truth against which \textsc{LLM} confabulations are directly falsifiable.}
    \label{fig:taxonomy}
\end{figure*}

\Cref{fig:taxonomy} shows the full taxonomy distributions.
On MovieLens-1M: $\Sup = 59.4\%$, $\Con = 25.9\%$,
$\Unv = 3.9\%$, $\LC = 10.7\%$.
On Amazon-Books: $\Sup = 48.1\%$, $\Con = 3.0\%$,
$\Unv = 45.7\%$, $\LC = 3.2\%$.
The contrast in hallucination type is the main result of the taxonomy analysis, with one caveat: the five-item rule alone labels almost all Unverifiable claims on Amazon-Books.
MovieLens-1M's high $\Con$ fraction is likely influenced by demographic
confabulation: gender, occupation, and age group are directly
falsifiable against ground-truth metadata in \texttt{users.dat}.
On Amazon-Books, 4267 of the 4322 Unverifiable claims receive this label because the user has fewer than five training items.

\subsection{Step 3: The Three-Gate Pre-Training H-Filter}
\label{sec:step3}

The design principle behind \textsc{HAFAR}'s filter is stated
once and applied consistently: intervene before the model ever
sees the contaminated signal.
The filter operates on $\Gsyn$ before training begins, applying
three independent, ordered gates that each target a different
class of unreliable signal.
What passes all three gates becomes $\Gfilt$, a conservative,
high-precision subset of synthetic pairs treated as trustworthy
training data.
What fails any gate is discarded entirely.
\Cref{alg:hfilter} presents the complete procedure as formal
pseudocode.

\paragraph{\gate{1}: User-Level H-Score Threshold}A user $u$ is admitted to augmentation if and only if
$\Hsc \leq \tauH$, where $\tauH = 0.25$ for MovieLens-1M and
$\tauH = 0.40$ for Amazon-Books.
On MovieLens-1M, the main C2 condition and the simulation use $\tau = 0.25$. In the sweep over $\{0.15, 0.20, 0.25, 0.30, 0.35, 0.40\}$, ARP is lowest at $\tau = 0.20$ and NDCG@10 is highest at $\tau = 0.35$, so the sweep does not single out 0.25. On Amazon-Books, $\tau = 0.40$ is used and has the lowest ARP in the sweep, although NDCG@10 is slightly higher at $\tau = 0.20$ to 0.30. Both sweeps were evaluated on the test split, so the threshold is not independent of the reported test results (\cref{sec:limits}); the sweep results are reported in \cref{sec:rq3}.
For a new task or dataset, the same sweep-and-select procedure
is the logic to follow: there is no closed-form rule for
predicting $\tauH$ in advance, and the two datasets studied here
land on different values precisely because their H-score
distributions differ (\cref{sec:step2}).
Users above this threshold have too large a fraction of
contradicted or unverifiable claims across their profiles to
contribute reliable signal, even their $S$~claims are suspect, because the generation process that produced them also
produced a high volume of fabrications.
On MovieLens-1M, after all three gates, $855$ users contribute a total of $4275$ retained synthetic
pairs.

\paragraph{\gate{2}: Claim-Level Taxonomy Filter}
For users who pass \gate{1}, the second gate operates at the
individual claim level.
Of the five attribute types in the profile, only
\texttt{liked\_genre} claims that received a Supported
label from the evidence function are retained.
Contradicted, Unverifiable, and Label-Unstable claims are discarded
regardless of which user generated them.
The remaining attribute types, \texttt{disliked\_genre},
\texttt{gender}, \texttt{age\_bucket}, and
\texttt{occupation}, are excluded entirely.
Disliked genres do not map cleanly to positive training edges in
a \textsc{BPR} framework; demographic attributes have
substantially high hallucination rates and do not correspond to
item-level features in the training graph in a way that
preserves claim semantics.
On Amazon-Books, Gate~2 uses $\tauS=0.03$.

\paragraph{\gate{3}: Cross-Seed Consensus Filter}
This gate addresses stochastic instability.
A claim survives \gate{3} only if it receives a Supported label
in at least $\minSF = 0.50$ of the valid generation seeds,
that is, in at least two of three seeds when all three are valid.
This removes claims that are artefacts of a single random seed
rather than stable representations of user preference, directly
targeting the \LC\ category defined in \cref{sec:problem:taxonomy}.

\begin{algorithm}[t]
\caption{Three-Gate Pre-Training H-Filter (HAFAR)}
\label{alg:hfilter}
\DontPrintSemicolon
\KwIn{users $\mathcal{U}$; profiles $\{p_s(u)\}_{s\in\mathcal{S}_u}$ over valid seeds $\mathcal{S}_u\subseteq\mathcal{S}$; H-scores $\{H(u)\}_{u\in\mathcal{U}}$; genre labels $\ell(u,\cdot)$; threshold $\tau$; seed fraction $\delta_{\mathrm{seed}}$; items per user $K$}
\KwOut{filtered synthetic pairs $G_{\mathrm{filtered}}$}
$G_{\mathrm{filtered}}\leftarrow\emptyset$\;
\ForEach{user $u\in\mathcal{U}$}{
  \tcp{Gate 1: user-level H-score filter}
  \lIf{$H(u)>\tau$}{\textbf{continue}}
  $T_u\leftarrow\emptyset$\;
  \ForEach{genre $v$ such that $(\texttt{liked\_genre},v)\in p_s(u)$ for some $s\in\mathcal{S}_u$}{
    \tcp{Gate 2: claim-level taxonomy filter}
    \lIf{$\ell(u,(\texttt{liked\_genre},v))\neq S$}{\textbf{continue}}
    \tcp{Gate 3: cross-seed consensus filter}
    $\phi_u(v)\leftarrow|\{s\in\mathcal{S}_u:(\texttt{liked\_genre},v)\in p_s(u)\}|\,/\,|\mathcal{S}_u|$\;
    \lIf{$\phi_u(v)\ge\delta_{\mathrm{seed}}$}{$T_u\leftarrow T_u\cup\{v\}$}
  }
  $\mathcal{C}_u\leftarrow\bigcup_{v\in T_u}\{i\in\mathcal{I}: v\in\attr(i)\}\setminus\mathcal{H}_u$\;
  $G_{\mathrm{filtered}}\leftarrow G_{\mathrm{filtered}}\cup\{(u,i): i\in\textsc{Select}(\mathcal{C}_u,K)\}$\;
}
\Return{$G_{\mathrm{filtered}}$}
\end{algorithm}

Assuming $H(u)$ and the per-user genre histograms behind $\ell(u,\cdot)$ are precomputed, \cref{alg:hfilter} runs in $O\big(|\mathcal{U}|\cdot|\mathcal{V}|\cdot(|\mathcal{S}|+|\mathcal{I}|)\big)$ time in the worst case: each user contributes at most $|\mathcal{V}|$ distinct genre claims, Gate~3 inspects at most $|\mathcal{S}|$ seeds per claim, and each retained genre matches at most $|\mathcal{I}|$ items. The output requires $O(|\mathcal{U}|\cdot K)$ memory. Here $\textsc{Select}(\mathcal{C}_u,K)$ returns $K$ items of $\mathcal{C}_u$ according to the dataset-specific rule of \cref{sec:conditions}.

The threshold $\tauH$ controls a quality-volume trade-off.
Lower $\tauH$ admits fewer but more reliable users; higher
$\tauH$ admits more users but accepts weaker signal quality.
We swept $\tauH$ over $\{0.15, 0.20, 0.25, 0.30, 0.35, 0.40\}$
on both datasets and evaluated the resulting \C{2} model on
both $\ARP$ and $\NDCG{10}$.
On MovieLens-1M, ARP ranges from 1703.4 to 1724.3 across $\tau\in\{0.15,\dots,0.40\}$, every value well below C1 (1781.5), while NDCG@10 stays between 0.2109 and 0.2143; the recovery is therefore insensitive to the choice of $\tau$ within this range, and we report $\tau=0.25$ as the main configuration. Even at $\tau=0.40$, where the filter admits 8985 pairs against 10340 under C1, ARP (1724.3) stays well below C1 (1781.5), so volume alone does not explain the recovery: at $\tau = 0.40$ the filter injects 87\% of the pairs that C1 injects. The $\tau = 0.25$ setting was trained twice and gave ARP 1724.7 (main run) and 1719.7 (sweep run). That single repeat differs by 5.0 units, so we do not interpret gaps of a few ARP units between thresholds.
On Amazon-Books the sweep is flat: ARP varies by 2.6 units (113.5 to 116.1) and NDCG@10 stays between 0.0436 and 0.0448, against C1 values of 150.1 and 0.0382. We use $\tau = 0.40$, which has the lowest ARP in the sweep; the differences between thresholds are small.
The weak sensitivity on Amazon-Books is consistent with its H-score composition: as \cref{sec:step2} shows, its Unverifiable claims come almost entirely from users with fewer than five training items. At $\tau = 0.40$, 1335 of the 3000 profiled users fail Gate 1; among the 1334 failing users who received taxonomy labels, 1285 (96.3\%) have fewer than five training items, so Gate 1 acts there largely as a minimum-history requirement rather than as a graded reliability threshold.
On MovieLens-1M, \C{2} recovers $91.3\%$ of the $\ARP$
degradation introduced by \C{1} and restores $\LTC$ to
levels statistically indistinguishable from \C{0}.
$\NDCG{10}$ under C2 is not significantly different from C0 ($p = 0.45$) or from C1 ($p = 0.19$). A non-significant test does not establish equivalence, but the point estimate is 0.0021 above C0.
On Amazon-Books the filtered condition improves all six metrics relative to both C0 and C1, subject to the item-selection and training-length differences in \cref{sec:conditions,sec:impl}.
On MovieLens-1M, the period-3 gate ablation does not separate the gates, because the unfiltered configuration already reaches ARP 1208.3 against 1203.1 for C0 (\cref{sec:rq4}).
Full results are reported in \cref{sec:results}.

\subsection{Step 4: Temporal Feedback Loop Analysis}
\label{sec:step4}

A single-period experiment answers one question, does na{\"i}ve
\textsc{LLM} augmentation introduce bias at training time,
but not the question that matters more in practice: what happens
next?
Real recommender systems are retrained continuously as new
interactions accumulate, and if the bias introduced by
hallucinated profiles is not corrected, it does not simply
persist, it feeds back into the next training cycle through
the recommendations the model produces.
If that dynamic compounds, the single-period harm measured in
\cref{sec:step1} understates the long-run cost by an unknown
factor.
This subsection tests whether \C{1}'s popularity drift grows
over time and whether \C{2} can hold the line.

The simulation protocol proceeds as follows.
At each period $t \in \{1, 2, 3\}$, the model trained at period
$t-1$ generates top-$k$ recommendation lists for every user.
A fixed interaction rule then simulates the next period's
behaviour by appending the highest-ranked relevant items from
those lists to each user's interaction history, the same rule
applied uniformly across all three conditions.
With updated histories in hand, we regenerate \textsc{LLM}
profiles using the same Mistral-7B-Instruct-v0.3 configuration,
temperature $0.7$, \texttt{top\_p} $= 0.9$, across all three
seeds.
Step~2 taxonomy labels and per-user H-scores are then
recomputed from scratch against the updated interaction
histories, since what counts as Supported or Contradicted
changes as users accumulate new interactions.
For \C{2}, $\Gfilt$ is rebuilt using the full three-gate filter
at $\tauH = 0.25$ for MovieLens-1M dataset and $\tauH = 0.40$ for Amazon dataset, applied to the freshly computed H-scores and
taxonomy labels.
LightGCN is retrained from scratch for each period, no
warm-starting, no weight inheritance, so that every evaluated
model reflects only the augmentation decisions made in that period.

The simulation results, including the period-3 gate ablation and $\tau$ sweep, are reported in \cref{sec:rq4}.

Full hyperparameter configurations for LightGCN, the BPR
training procedure, the feedback loop simulation rule, and the
\textsc{LLM} generation setup are reported in \cref{sec:setup}.
%% ============================================================
%%  SECTION 5 — Experimental Setup
%% ============================================================

\section{Experimental Setup}
\label{sec:setup}

This section documents all datasets, evaluation metrics,
experimental conditions, and implementation details required
to reproduce the experiments.

\subsection{Datasets}
\label{sec:datasets}

We evaluate \textsc{HAFAR} on two datasets that differ
substantially in ontology richness, a deliberate design
choice that tests whether the framework generalises beyond
settings with rich demographic ground truth.

\paragraph{MovieLens-1M}
The MovieLens-1M dataset~\citep{harper2015movielens} contains 998428 interactions (798742 in the training split) between 6034 users and 3260 items, with an interaction sparsity of 94.92\%
(\Cref{tab:dataset_stats}).
We iteratively keep users with at least 20 and items with at least 10 interactions, then split by timestamp into $80\%$
training, $10\%$ validation, and $10\%$ test sets.
MovieLens-1M provides rich demographic ground truth: 18 genre
classes from \texttt{movies.dat}, and gender, age group, and
occupation from \texttt{users.dat}. This demographic metadata forms the ontology against which
\textsc{LLM}-generated preference claims are verified by the
evidence function, without it, demographic hallucinations
would be undetectable and would accumulate in the Unverifiable
rather than the Contradicted category.

\paragraph{Amazon-Books}
The Amazon-Books dataset~\citep{he2016upsdowns} contains $368{,}221$ purchase interactions among $38{,}032$ users and $17{,}550$ items after 5-core filtering; each user's last interaction is held out for testing and the second-to-last for validation.
Unlike MovieLens-1M, Amazon-Books provides no user demographic
metadata; the ontology is behavioural only, constructed from the
genre and category labels present in purchased item metadata.
We include this dataset deliberately: if \textsc{HAFAR} requires
rich demographic ground truth to function, it is not a
general-purpose framework, and including books as a second
evaluation domain tests robustness directly.
The absence of demographic metadata, together with the five-item rule, produces the cross-dataset contrast in hallucination type reported in \cref{sec:step2}: most unreliable claims on Amazon-Books are Unverifiable, whereas most on MovieLens-1M are Contradicted. \Cref{tab:dataset_stats} summarises key dataset statistics.
\begin{table}[t]
\caption{Dataset statistics after the filtering described in \cref{sec:datasets}. Sparsity is defined as
$1-\frac{|\text{Interactions}|}{|U|\times|I|}$.}
\label{tab:dataset_stats}
\centering
\large
\setlength{\tabcolsep}{8pt}
\renewcommand{\arraystretch}{1.6}
\begin{tabular}{lrrrr}
\toprule
Dataset & Users & Items & Interactions & Sparsity \\
\midrule
MovieLens-1M & 6034 & 3260 & 998428 & 94.92\% \\
Amazon-Books & 38032 & 17550 & 368221 & 99.94\% \\
\bottomrule
\end{tabular}
\end{table}

\subsection{Evaluation Metrics}
\label{sec:metrics}

We evaluate across six metrics spanning recommendation accuracy
and fairness/diversity.
The primary evaluation cutoff is $k = 10$; ARP, LTC, CC and Gini are computed on top-20 lists; $k = 20$ results are available in the repository.

\emph{Normalised Discounted Cumulative Gain} at $k$
($\NDCG{k}$) measures ranking quality by assigning
logarithmically discounted credit to relevant items appearing
earlier in the top-$k$ list; it is our primary accuracy metric.
\emph{Hit Rate} at $k$ ($\HR{k}$) is the fraction of test users
for whom at least one relevant item appears in the top-$k$
recommendation list; it provides a binary accuracy signal
complementary to $\NDCG{k}$.
\emph{Average Recommendation Popularity} ($\ARP$) is the mean training-set interaction count of all recommended items across all users;
higher values indicate a stronger bias toward frequently
interacted-with items.
\emph{Long-Tail Coverage} ($\LTC$) is the share of recommended items that belong to the long tail, defined as the bottom 80\% of items by training-set interaction count; lower values indicate that niche
content is being systematically under-recommended.
\emph{Catalogue Coverage} ($\CC$) is the fraction of the total
item catalogue $\EI$ that is recommended to at least one user
across the full test set; it captures the breadth of the
recommendation distribution.
The \emph{Gini exposure coefficient} ($\Gini$) measures
inequality in item recommendation frequency across the recommended items $\mathcal{I}_{\mathrm{rec}}=\bigcup_u L_k(u)$, with
higher values indicating that a small number of items absorb a
disproportionate share of all recommendations.

Formally, for a top-$k$ recommendation list $L_k(u)$ per user
$u$ with relevance indicator $\mathrm{rel}(u,i) \in \{0,1\}$:
\begin{align}
    \NDCG{k} &= \frac{1}{|\EU_{\mathrm{test}}|}
        \sum_{u \in \EU_{\mathrm{test}}}
        \frac{\mathrm{DCG}_k(u)}{\mathrm{IDCG}_k(u)},
        \quad
        \mathrm{DCG}_k(u) = \sum_{i=1}^{k}
        \frac{\mathrm{rel}(u, i)}{\log_2(i+1)}, \\
    \HR{k} &= \frac{1}{|\EU_{\mathrm{test}}|}
        \sum_{u \in \EU_{\mathrm{test}}}
        \mathbbm{1}\!\left[\exists\, i \in L_k(u) :
        \mathrm{rel}(u,i) = 1\right], \\
    \ARP &= \frac{1}{|\EU_{\mathrm{test}}|}
        \sum_{u \in \EU_{\mathrm{test}}} \frac{1}{k}
        \sum_{i \in L_k(u)} \mathrm{pop}(i), \\
    \mathrm{LTC} &= \frac{\sum_{u}|\{i\in L_k(u): i\in\mathcal{I}_{\mathrm{tail}}\}|}{\sum_{u}|L_k(u)|}, \\
    \CC &= \frac{\left|\bigcup_{u} L_k(u)\right|}{|\EI|}, \\
    \mathrm{Gini} &= \frac{\sum_{i\in\mathcal{I}_{\mathrm{rec}}}\sum_{j\in\mathcal{I}_{\mathrm{rec}}}|c_i-c_j|}{2\,|\mathcal{I}_{\mathrm{rec}}|\sum_{i\in\mathcal{I}_{\mathrm{rec}}}c_i},
\end{align}
where $\mathrm{pop}(i)$ is the training-set interaction count of
item $i$, $\mathcal{I}_{\mathrm{tail}}$ is the bottom-$80\%$ of
items by training-set interaction count, and $c_i$ is the number
of times item $i$ is recommended across all users.

$\NDCG{k}$ and $\HR{k}$ are our primary accuracy metrics; the
paper's central claim does not depend on improving them, but
they must not be degraded.
$\ARP$, $\LTC$, $\Gini$, and $\CC$ are the primary
fairness and diversity metrics against which the harm of \C{1}
and the recovery of \C{2} are assessed.

All pairwise metric comparisons use a two-sided Wilcoxon
signed-rank test~\citep{wilcoxon1945} on per-user $\NDCG{10}$
scores, treating each user as a paired observation across
conditions.
$\ARP$, $\LTC$, and $\Gini$ comparisons use a paired permutation test over users ($B = 2000$): in each permutation, each user's recommendation list is swapped between the two conditions with probability $1/2$, so the smallest attainable $p$-value is $1/2001 \approx 0.0005$. We apply Holm's correction across the 21 comparisons in \cref{tab:full_stats}; the 17 results significant at 0.05 remain significant.
Significance is reported at three levels throughout:
$^{*}p < 0.05$, $^{**}p < 0.01$, $^{***}p < 0.001$.
Test statistics are reported alongside $p$-values for all
primary comparisons.

\subsection{Experimental Conditions}
\label{sec:conditions}

We define three experimental conditions, held constant across
both datasets and all evaluation periods.

\paragraph{\C{0} — Baseline}
LightGCN is trained on the observed interactions $G$ with
no augmentation of any kind.
\C{0} is the reference condition against which both \C{1} harm
and \C{2} recovery are measured; all metric differences are
reported relative to this baseline.

\paragraph{\C{1} — Na{\"i}ve Augmentation}
LightGCN is trained on the augmented graph
$G' = G \cup \Gsyn$, where $\Gsyn$ is constructed from the raw,
unfiltered Mistral-7B-Instruct-v0.3 profiles generated under
seed $42$.
No hallucination detection, taxonomy filtering, or consensus
checking is applied; for each profiled user whose seed-42 profile parses and contains at least one in-vocabulary liked genre (2068 users on MovieLens-1M and 2989 on Amazon-Books), five items are selected from the items of the claimed genres that are not in the user's training history: uniformly at random on MovieLens-1M, and the five most popular such items on Amazon-Books.
On MovieLens-1M, this adds $10340$ synthetic pairs, a
$1.29\%$ increase over the training interaction count.

\paragraph{\C{2} — H-Filtered Augmentation}
LightGCN is trained on the filtered graph
$G \cup \Gfilt$, where $\Gfilt$ is the output of the full
three-gate filter described in \cref{sec:step3}, applied at $\tauH = 0.25$ for MovieLens-1M and $\tauH = 0.40$ for Amazon-Books, retaining only Supported, seed-stable
\texttt{liked\_genre} claims from users whose H-score meets the
threshold.
On MovieLens-1M, this yields $4275$ synthetic pairs, a
$0.54\%$ increase over the training interaction count, reflecting the filter's
precision-over-volume design philosophy.
On MovieLens-1M, the five items are drawn uniformly as in C1; the candidate pool concatenates the item lists of the selected genres, so items belonging to several of these genres are proportionally more likely to be drawn. On Amazon-Books, items are taken from the popularity bands 6--9, 10--20, 21--50 and 51--150, one per band first, preferring genres used fewer than twice, and the remaining slots are filled from all bands. The Amazon-Books C1 and C2 conditions therefore differ in item-selection rule as well as in filtering, and the Amazon-Books recovery cannot be attributed to filtering alone. The injected items differ strongly in popularity: their mean training-set interaction count is 421.4 under C1 and 30.7 under C2.

On MovieLens-1M, the H-scores used by Gate~1 are computed from ratings of at least 4 over the full rating log, which includes the validation and test periods, whereas Gate 2 uses the training split only. The user selection therefore uses behaviour from the evaluation periods. NDCG@10 under C2 is not significantly different from C0 ($p = 0.45$), but we have not re-run Gate 1 with training-only histories.

\subsection{Implementation Details}
\label{sec:impl}

\Cref{tab:hyperparams} presents the complete hyperparameter
configuration for both LightGCN and the H-filter.
On MovieLens-1M, all three conditions use identical LightGCN architecture and training settings. On Amazon-Books, C0 and C1 in the single-period comparison were trained for at most 120 epochs with patience 15, whereas C2 and all simulation periods use 200 epochs with patience 20, so the single-period Amazon-Books comparison confounds filtering with training length.
The LightGCN architectural hyperparameters (embedding dimension,
propagation layers, learning rate, batch size) follow the
default configuration reported in the original LightGCN
paper~\citep{lightgcn2020} and are not re-tuned here.
The \textsc{HAFAR}-specific parameters, the H-score threshold
$\tauH$ and the Unverifiable weight $\lambdaUV$, are the ones
we tune: their sensitivity is assessed via the threshold sweep
in \cref{sec:rq3} and the three-point $\lambdaUV$ sensitivity
analysis in Appendix~\ref{app:ablations}, and a gate ablation at period 3 is reported in \cref{sec:rq4}.

\paragraph{LightGCN configuration}
Embeddings are 64-dimensional; the graph convolution uses three
propagation layers, and $\ell_2$ regularisation is applied at
$\lambda = 1 \times 10^{-4}$.
These architectural settings follow the default configuration
recommended in the original LightGCN
paper~\citep{lightgcn2020} and are held fixed across all three
conditions (\C{0}, \C{1}, \C{2}) rather than re-tuned, so that
metric differences are attributable to augmentation quality
rather than backbone configuration.
The model is optimised with Adam at a learning rate of
$1 \times 10^{-3}$ and batch size of $2048$, using BPR
loss~\citep{bpr2009} with one negative sample drawn uniformly
at random per positive interaction.
Training runs for a maximum of $80$ epochs for MovieLens-1M with early stopping at patience of $10$, while Amazon-Books uses $200$ epochs with patience of $20$ as it is a sparser dataset. Both setups are monitored on validation $\NDCG{10}$. All embeddings are initialised with Xavier uniform
initialisation~\citep[cf.][]{lightgcn2020}.

\paragraph{LLM and H-filter configuration}
Profile generation uses Mistral-7B-Instruct-v0.3 at temperature
$0.7$, \texttt{top\_p} $ = 0.9$, and \texttt{max\_tokens} $= 180$ (300 on Amazon-Books), across seeds $\{42, 43, 44\}$.
The H-filter is applied at $\tauH = 0.25$ for MovieLens-1M, retaining only
claims with taxonomy label \Sup\ in the
\texttt{liked\_genre} attribute, with a minimum seed
consensus fraction of $\minSF = 0.50$.
The H-score weighting parameter is $\lambdaUV = 0.5$.
Genre evidence thresholds are $\tauS=0.05$ and $\tauC=0.005$; on Amazon-Books, Gate~2 uses $\tauS=0.03$.
Lexical canonicalisation is applied to all \textsc{LLM} outputs
before ontology matching to normalise surface variation in genre
names and demographic labels.

\paragraph{Feedback loop simulation}
At each period $t \in \{1,2,3\}$, top-$k$ recommendation lists are generated for every user ($k = 30$ on MovieLens-1M, $k = 20$ on Amazon-Books). Each user's history is then updated with up to three items (MovieLens-1M) or two items (Amazon-Books) from the list, preferring validation-period positives and topping up with the highest-ranked remaining list items, a fixed rule applied uniformly across conditions.
LightGCN is retrained from scratch at each period, no weight
inheritance, to isolate the effect of augmentation quality
on learned embeddings.

\begin{table}[t]
    \caption{LightGCN and H-filter hyperparameters used in
             all experiments.
             Identical LightGCN settings are applied across
             all three conditions (\C{0}, \C{1}, \C{2}).}
    \label{tab:hyperparams}
    \centering
    \footnotesize
    \setlength{\tabcolsep}{4pt}
    \renewcommand{\arraystretch}{0.85}
        \begin{tabular}{@{} l >{\raggedright}p{4.2cm} >{\raggedright\arraybackslash}p{2.8cm} @{}}
        \toprule
        \textbf{Component} &
        \textbf{Parameter} &
        \textbf{Value} \\
        \midrule
        \multirow{10}{*}{LightGCN}
            & Embedding dimension
                & $64$ \\
            & Graph convolutional layers
                & $3$ \\
            & $\ell_2$ regularisation
                & $1 \times 10^{-4}$ \\
            & Learning rate (Adam)
                & $1 \times 10^{-3}$ \\
            & Batch size
                & $2048$ \\
            & Negatives per positive
                & $1$ \\
            & Maximum epochs for MovieLens-1M
                & $80$ \\
            & Early-stopping patience for MovieLens-1M
                & $10$ (val.\ $\NDCG{10}$) \\
            & Maximum epochs for Amazon-Books
                & $200$ \\
            & Early-stopping patience for Amazon-Books
                & $20$ (val.\ $\NDCG{10}$) \\
        \midrule
        \multirow{4}{*}{Mistral-7B}
            & Temperature
                & $0.7$ \\
            & \texttt{top\_p}
                & $0.9$ \\
            & \texttt{max\_tokens}
                & $180$ (ML-1M) / $300$ (Books) \\
            & Generation seeds
                & $\{42,\;43,\;44\}$ \\
        \midrule
        \multirow{7}{*}{H-Filter}
            & H-score threshold $\tauH$
                & $0.25$(ML-1M) / $0.40$(Books) \\
            & Unverifiable weight $\lambda$
                & $0.5$ \\
            & Allowed taxonomy categories
                & $\{\Sup\}$ \\
            & Min.\ seed fraction $\minSF$
                & $0.50$ \\
            & Allowed attributes
                & \texttt{liked\_genre} \\
            & Items per user $K$
                & $5$ \\
            & Books item selection
                & popularity bands 6--150 \\
        \midrule
        \multirow{2}{*}{Evidence thresholds}
            & Support threshold $\tauS$
                & $0.05$ (Books Gate~2: $0.03$) \\
            & Contradiction threshold $\tauC$
                & $0.005$ \\
        \midrule
        \multirow{3}{*}{Simulation}
            & Top-$k$ list length
                & $30$ (ML-1M) / $20$ (Books) \\
            & Clicks per user per period
                & $3$ (ML-1M) / $2$ (Books) \\
            & Retraining strategy
                & From scratch (no warm-start) \\
        \bottomrule
        \end{tabular}
        \begin{tablenotes}[flushleft]\small
            \item BPR loss with uniform negative sampling
                  is used throughout.
                  Xavier uniform initialisation is applied
                  to all embedding matrices.
                  Early stopping monitors validation
                  $\NDCG{10}$ with patience of $10$ (MovieLens-1M) and $20$ (Amazon-Books).
            \item[] The LightGCN block follows the default
                  configuration from the original LightGCN
                  paper~\citep{lightgcn2020} and is held fixed,
                  not re-tuned. The H-Filter block ($\tauH$,
                  $\lambdaUV$) contains \textsc{HAFAR}'s own
                  tuned parameters; their sensitivity is
                  assessed in \cref{sec:rq3} and
                  Appendix~\ref{app:ablations}.
        \end{tablenotes}
\end{table}
%% ============================================================
%%  SECTION 6 — Results and Discussion
%% ============================================================

\section{Results and Discussion}
\label{sec:results}

We organise the results around four research questions, each stated at the start of its subsection.
Each subsection opens with the question, states the one-sentence
answer immediately, and then provides the quantitative evidence
and mechanistic interpretation.
\Cref{sec:limits} closes the section with a candid statement of
scope boundaries.

\subsection{RQ1: Harm of Na{\"i}ve LLM Augmentation}
\label{sec:rq1}

\textbf{RQ1:} \textit{Does na{\"i}ve \textsc{LLM} profile
augmentation introduce measurable popularity bias and diversity
degradation in the trained recommender model?}

It does on both datasets: ARP rises ($p \leq 0.0005$) and LTC falls ($p = 0.0015$ on MovieLens-1M, $p \leq 0.0005$ on Amazon-Books), although the Amazon-Books LTC change is small (0.0020, 2.1\%).
\Cref{tab:harm} reports the full \C{0} versus \C{1} comparison.
On MovieLens-1M, training on $G' = G \cup \Gsyn$ raises $\ARP$
by $62.1$ units relative to \C{0}, reduces $\LTC$ by
$0.0254$, increases the Gini exposure coefficient by $0.0081$,
and reduces catalogue coverage by $0.0049$.
On Amazon-Books the magnitudes are smaller but directionally identical for ARP, LTC and Gini: ARP rises by 17.68 (13.4\%), LTC falls by 0.0020 (2.1\%), and Gini increases by 0.0156. NDCG@10 rises by 0.0087 on MovieLens-1M and falls by 0.0029 on Amazon-Books. ARP differences are significant at $p \leq 0.0005$ on both datasets, LTC differences at $p = 0.0015$ (MovieLens-1M) and $p \leq 0.0005$ (Amazon-Books), and NDCG@10 differences at $p = 0.006$ and $p = 0.0003$, by paired permutation tests (ARP, LTC, Gini) and Wilcoxon signed-rank tests (NDCG@10). Gini was tested on Amazon-Books ($p \leq 0.0005$); on MovieLens-1M the period-0 test of the simulation gives $p = 0.24$.

\begin{table}[t]
    \caption{\C{0} vs.\ \C{1}: na{\"i}ve augmentation harm
             across six metrics on both datasets.
             Arrows indicate the direction typically associated with reduced recommendation diversity or fairness, although some metrics may improve under augmentation depending on catalogue expansion effects.
             Significance markers apply to the \C{1}
             vs.\ \C{0} difference.}
    \label{tab:harm}
    \centering
        \begin{tabular}{@{} l l r r r r @{}}
        \toprule
        & &
        \multicolumn{2}{c}{\textbf{MovieLens-1M}} &
        \multicolumn{2}{c}{\textbf{Amazon-Books}} \\
        \cmidrule(lr){3-4}\cmidrule(lr){5-6}
        \textbf{Metric} &
        \textbf{Dir.} &
        \textbf{\C{0}} &
        \textbf{\C{1}} &
        \textbf{\C{0}} &
        \textbf{\C{1}} \\
        \midrule
        $\NDCG{10}$
            & {---}
            & 0.2100 & {0.2187\tnote{**}}
            & 0.0411 & {0.0382\tnote{***}} \\
        $\HR{10}$
            & {---}
            & 0.5889 & 0.6121
            & 0.0803 & 0.0759 \\
        $\CC$
            & {---}
            & 0.1613 & 0.1564
            & 0.4600 & 0.4765 \\
        $\ARP$
            & {$\uparrow$}
            & 1719.3513 & {1781.4799\tnote{***}}
            & 132.4159 & {150.0930\tnote{***}} \\
        $\LTC$
            & {$\downarrow$}
            & 0.0768 & {0.0514\tnote{**}}
            & 0.0951 & {0.0930\tnote{***}} \\

        $\Gini$
            & {$\uparrow$}
            & 0.8583 & 0.8664
            & 0.8175 & {0.8331\tnote{***}} \\
        \bottomrule
        \end{tabular}
        \begin{tablenotes}[flushleft]\small
            \item[\textbf{**}]
                $p < 0.01$.
            \item[\textbf{***}]
                $p < 0.001$;
                paired permutation test
                ($B=2000$; smallest attainable $p=0.0005$)
                on $\ARP$, $\LTC$, $\Gini$;
                Wilcoxon signed-rank test on
                per-user $\NDCG{10}$.
                Gini was not tested on MovieLens-1M in this comparison;
                the period-0 run of the simulation, a separate training run,
                gives $p=0.24$.
        \end{tablenotes}
\end{table}

\cref{fig:genre_shift} shows one candidate mechanism on MovieLens-1M. LLM-generated profiles tend to over-represent Comedy and Drama, two of the highest-interaction genres in that catalogue. When these claims become synthetic edges, the training graph gains edges toward items in popular genres. We did not isolate this mechanism: the injected items under C1 are only modestly more popular on average than under C2 (mean training-set popularity 270.6 against 251.9), and C1 adds 2.4 times as many edges (10340 against 4275). The experiments in \cref{sec:rq3} narrow the explanation, because C2 with 8985 pairs at $\tau = 0.40$ raises ARP by only 5.0 units over C0 (1724.3 against 1719.4), against 62.1 units for C1 with 10340 pairs, but they do not identify the cause.

\subsection{RQ2: Taxonomy Distribution and H-Score}
\label{sec:rq2}

\textbf{RQ2:} \textit{Can \textsc{LLM}-generated preference
claims be reliably classified by the four-category hallucination
taxonomy, and what is the distribution of hallucination types
across datasets?}

The taxonomy assigns each claim exactly one label on both datasets, and the population-level H-score shows that a substantial share of generated claims is contradicted by, or cannot be verified against, user records before filtering is applied.
On MovieLens-1M: $\Sup = 59.4\%$, $\Con = 25.9\%$,
$\Unv = 3.9\%$, $\LC = 10.7\%$, yielding $\bar{H}_{0.5}=0.29$.
On Amazon-Books: $\Sup = 48.1\%$, $\Con = 3.0\%$,
$\Unv = 45.7\%$, $\LC = 3.2\%$, yielding $\bar{H}_{0.5}=0.26$.
\Cref{fig:taxonomy} shows the full taxonomy distributions and
H-score histograms for both datasets.

The cross-dataset contrast in hallucination type is the main result of the taxonomy analysis, with one caveat: the five-item rule alone labels almost all Unverifiable claims on Amazon-Books.
MovieLens-1M's Contradicted fraction of $25.9\%$ may be driven by demographic confabulation, since gender, occupation and age group are directly falsifiable against \texttt{users.dat}.
On Amazon-Books, 4267 of the 4322 Unverifiable claims receive this label because the user has fewer than five training items.

As noted in \cref{sec:step2}, the history--H correlation on Amazon-Books ($\rho=-0.81$) is driven by users with fewer than five training items, and on MovieLens-1M it is weak ($\rho=-0.04$).
With the taxonomy and H-score in hand, we now have the
diagnostic infrastructure needed to build the filter, which
we described in \Cref{sec:step3}.

\subsection{RQ3: H-Filter Recovery Without Accuracy Loss}
\label{sec:rq3}

\textbf{RQ3:} \textit{Does the three-gate H-filter (\C{2})
recover diversity and fairness metrics without sacrificing
ranking accuracy?}

\begin{figure}[t]
    \centering
    \includegraphics[width=\linewidth,height=0.8\textheight,keepaspectratio]
        {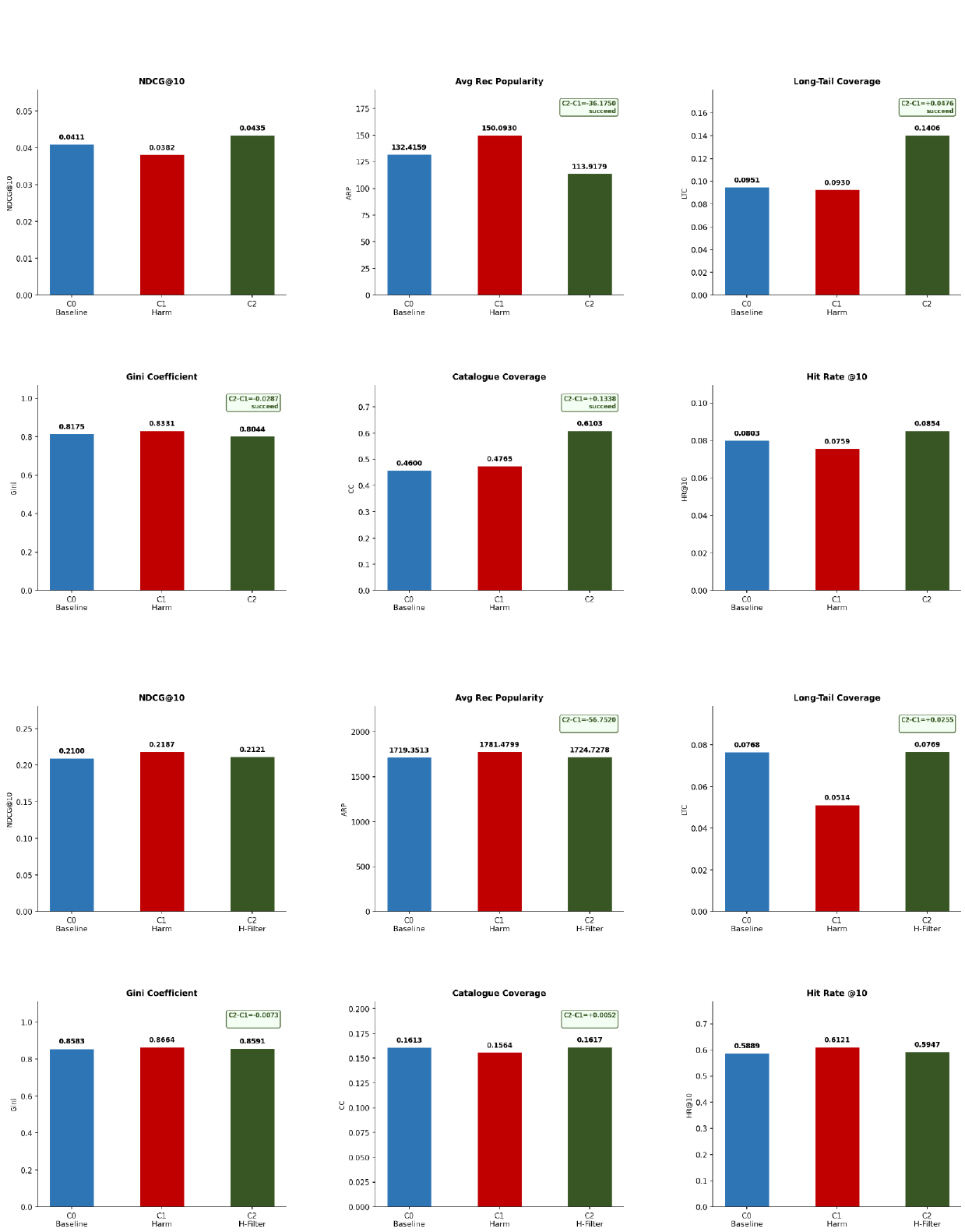}
    \caption{Bar chart comparison of \C{0}, \C{1}, and \C{2}
             across all six evaluation metrics
             ($\NDCG{10}$, $\HR{10}$, $\ARP$, $\LTC$, $\CC$,
             $\Gini$) on MovieLens-1M (bottom) and Amazon-Books
             (top).
             On MovieLens-1M, C2 returns ARP and LTC to the C0 level with no significant change in NDCG@10; on Amazon-Books, C2 improves all six metrics relative to both C0 and C1 (see \cref{sec:conditions,sec:impl} for the confounds).
             Annotated deltas show the \C{2}$-$\C{1} difference
             for primary fairness metrics.}
    \label{fig:main_results}
\end{figure}

On MovieLens-1M, \C{2} recovers $91.3\%$ of the $\ARP$
degradation introduced by \C{1} and restores LTC to the C0 level, while NDCG@10 is not significantly different from C0.
\Cref{tab:main} presents the full \C{0}/\C{1}/\C{2} comparison.
The specific numbers: \C{2} achieves $\ARP = 1724.7$ against
\C{0}'s $1719.4$ and \C{1}'s $1781.5$, a recovery of 56.8 of the 62.1-unit harm; the C2-versus-C1 ARP difference has $p = 0.0005$, whereas C2 versus C0 has $p = 0.75$.
$\LTC$ under \C{2} is $0.0769$ compared to \C{0}'s $0.0768$
and \C{1}'s $0.0514$; the C2-versus-C0 difference is 0.00004 ($p = 1.0$), so LTC returns to the C0 level.
$\NDCG{10}$ shifts by $ +0.002$ (\C{2} $  = 0.2121 $ versus 
\C{0} $   =  0.2100  $), which is not statistically significant ($p = 0.45$). The point estimate is above C0, so we find no accuracy cost, although a non-significant test does not establish equivalence.
On Amazon-Books, the filtered condition improves all six metrics relative to both C0 and C1, including NDCG@10 (+5.9\% over C0, +13.8\% over C1). These gains carry the item-selection and training-length differences described in \cref{sec:conditions,sec:impl}.
\Cref{fig:main_results} visualises the \C{0}/\C{1}/\C{2}
comparison across all metrics on both datasets.

\begin{table}[t]
    \caption{\C{0} vs.\ \C{1} vs.\ \C{2} on all six metrics for both datasets. On MovieLens-1M, C2 recovers 91.3\% of the ARP increase and restores LTC to the C0 level, with no significant change in NDCG@10 relative to C0.
             The ``Better'' column indicates the direction of
             improvement.
             Best fairness/diversity value per metric
             \textbf{bolded}.}
    \label{tab:main}
    \centering
        \footnotesize
        \setlength{\tabcolsep}{4pt}
        \begin{tabular}{@{} l l r r r r r r @{}}
        \toprule
        & &
        \multicolumn{3}{c}{\textbf{MovieLens-1M}} &
        \multicolumn{3}{c}{\textbf{Amazon-Books}} \\
        \cmidrule(lr){3-5}\cmidrule(lr){6-8}
        \textbf{Metric} &
        \textbf{Better} &
        \textbf{\C{0}} &
        \textbf{\C{1}} &
        \textbf{\C{2}} &
        \textbf{\C{0}} &
        \textbf{\C{1}} &
        \textbf{\C{2}} \\
        \midrule
        $\NDCG{10}$
            & {$\uparrow$}
            & 0.2100
            & 0.2187
            & 0.2121$^{\mathrm{ns}}$
            & 0.0411
            & 0.0382
            &{0.0435\tnote{***}} \\
        $\HR{10}$
            & {$\uparrow$}
            & 0.5889
            & 0.6121
            & 0.5947
            & 0.0803
            & 0.0759
            & 0.0854 \\
        $\ARP$
            & {$\downarrow$}
            & \textbf{1719.3513}
            & 1781.4799
            & {1724.7278\tnote{ns}}
            & 132.4159
            & 150.0930
            & {\textbf{113.9179}\tnote{***}} \\
        $\LTC$
            & {$\uparrow$}
            & 0.0768
            & 0.0514
            & {\textbf{0.0769}\tnote{ns}}
            & 0.0951
            & 0.0930
            & {\textbf{0.1406}\tnote{***}} \\
        $\CC$
            & {$\uparrow$}
            & 0.1613
            & 0.1564
            & \textbf{0.1617}
            & 0.4600
            & 0.4765
            & \textbf{0.6103} \\
        $\Gini$
            & {$\downarrow$}
            & \textbf{0.8583}
            & 0.8664
            & {0.8591}$^{\mathrm{ns}}$
            & 0.8175
            & 0.8331
            & {\textbf{0.8044}\tnote{***}} \\
        \bottomrule
        \end{tabular}
        \begin{tablenotes}[flushleft]\small
            \item[\textbf{***}]
                $p < 0.001$;
            \item[\textbf{**}]
                $p < 0.01$;
            \item[\textbf{ns}]
                not statistically significant vs.\ \C{0}.
            \item Superscripts denote \C{2} vs.\ \C{0}
                  comparisons;
                  paired permutation tests on $\ARP$,
                  $\LTC$, $\Gini$;
                  Wilcoxon signed-rank on per-user
                  $\NDCG{10}$.
        \end{tablenotes}
\end{table}
\noindent

The recovery is not explained by a change in the claimed-genre mix. In the claimed-genre tallies recorded for the injected pairs, Comedy and Drama make up 48.8\% under C2 (6265 of 12830) and 45.6\% under C1 (14200 of 31120). Nor is it explained by volume, since C2 at $\tau = 0.40$ injects 8985 pairs, 87\% of the C1 volume, and its ARP is 1724.3, against 1719.4 for C0. What differs is whether a claim is supported by the user's own history: C2 keeps only Supported, seed-stable \texttt{liked\_genre} claims, whereas C1 also injects Contradicted and Unverifiable claims. Because C2 still injects 87\% of the C1 volume at $\tau = 0.40$, where Gate 1 is less restrictive, this result is consistent with the claim-level gates (Gates 2 and 3) doing most of the work on MovieLens-1M. We state it as an interpretation, because the experiments contain no volume-matched control with randomly chosen claims. The central finding of this research question is that ARP and LTC return to their C0 levels without a significant change in NDCG@10.

\begin{figure}[t]
    \centering
    \includegraphics[width=\linewidth]
        {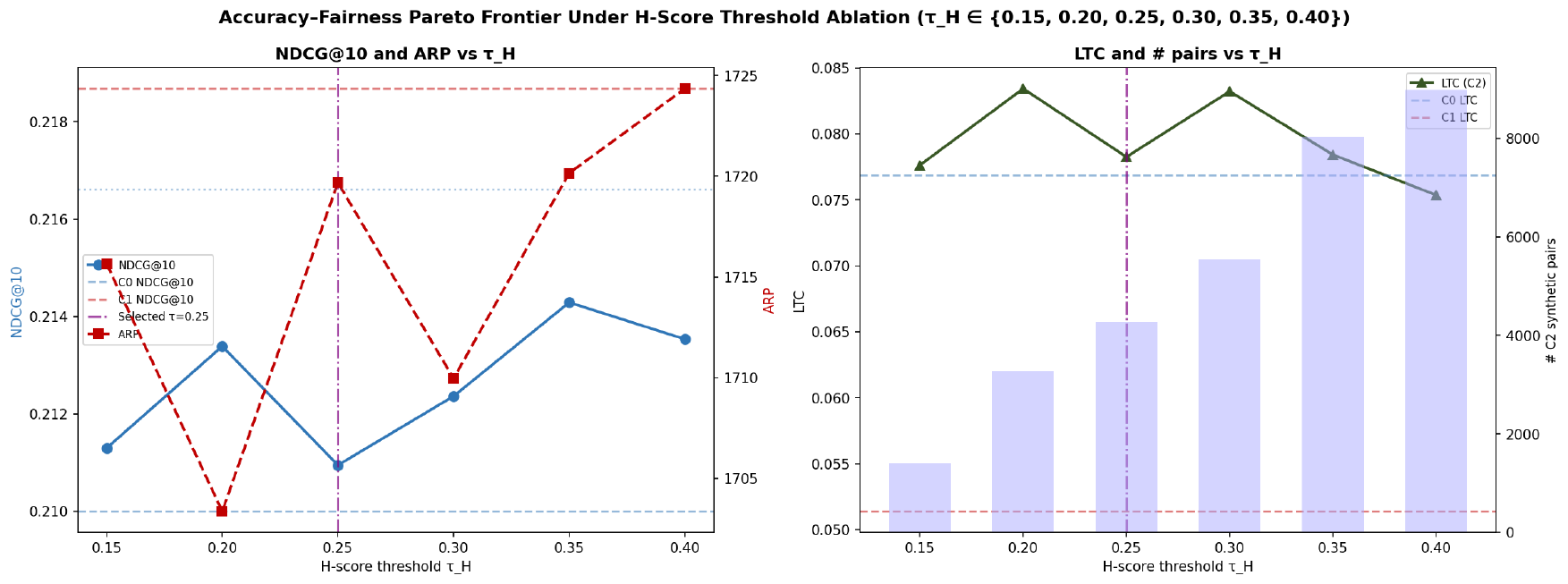}
    \caption{Threshold sweep for the H-score filter on MovieLens-1M, $\tauH \in \{0.15, 0.20, 0.25, 0.30, 0.35, 0.40\}$. Left panel: $\NDCG{10}$ (left $y$-axis) and $\ARP$ (right $y$-axis); ARP stays between 1703.4 and 1724.3 across the sweep, every value below C1. Right panel: $\LTC$ and the number of C2 synthetic pairs. Dotted reference lines show the \C{0} (baseline) and \C{1} (na{\"i}ve augmentation) values; the vertical dash-dot line marks the selected $\tau=0.25$.}
    \label{fig:pareto}
\end{figure}

\Cref{fig:pareto} shows the threshold sweep as ARP versus NDCG@10 across $\tau\in\{0.15,0.20,0.25,0.30,0.35,0.40\}$. ARP ranges from 1703.4 to 1724.3, every value well below C1 (1781.5), while NDCG@10 stays between 0.2109 and 0.2143, so the recovery is insensitive to $\tau$ within this range.
We have not run a static gate ablation, and the period-3 ablation in \cref{sec:rq4} does not separate the gates, so the contribution of each gate remains open.

\subsection{RQ4: Temporal Persistence and Its Mitigation}
\label{sec:rq4}

\textbf{RQ4:} \textit{Does \textsc{LLM} hallucination compound
popularity bias over simulated deployment periods, and does
H-filtering prevent this compounding?}

\begin{figure*}[t]
    \centering
    \includegraphics[width=\textwidth,height=0.85\textheight,keepaspectratio]{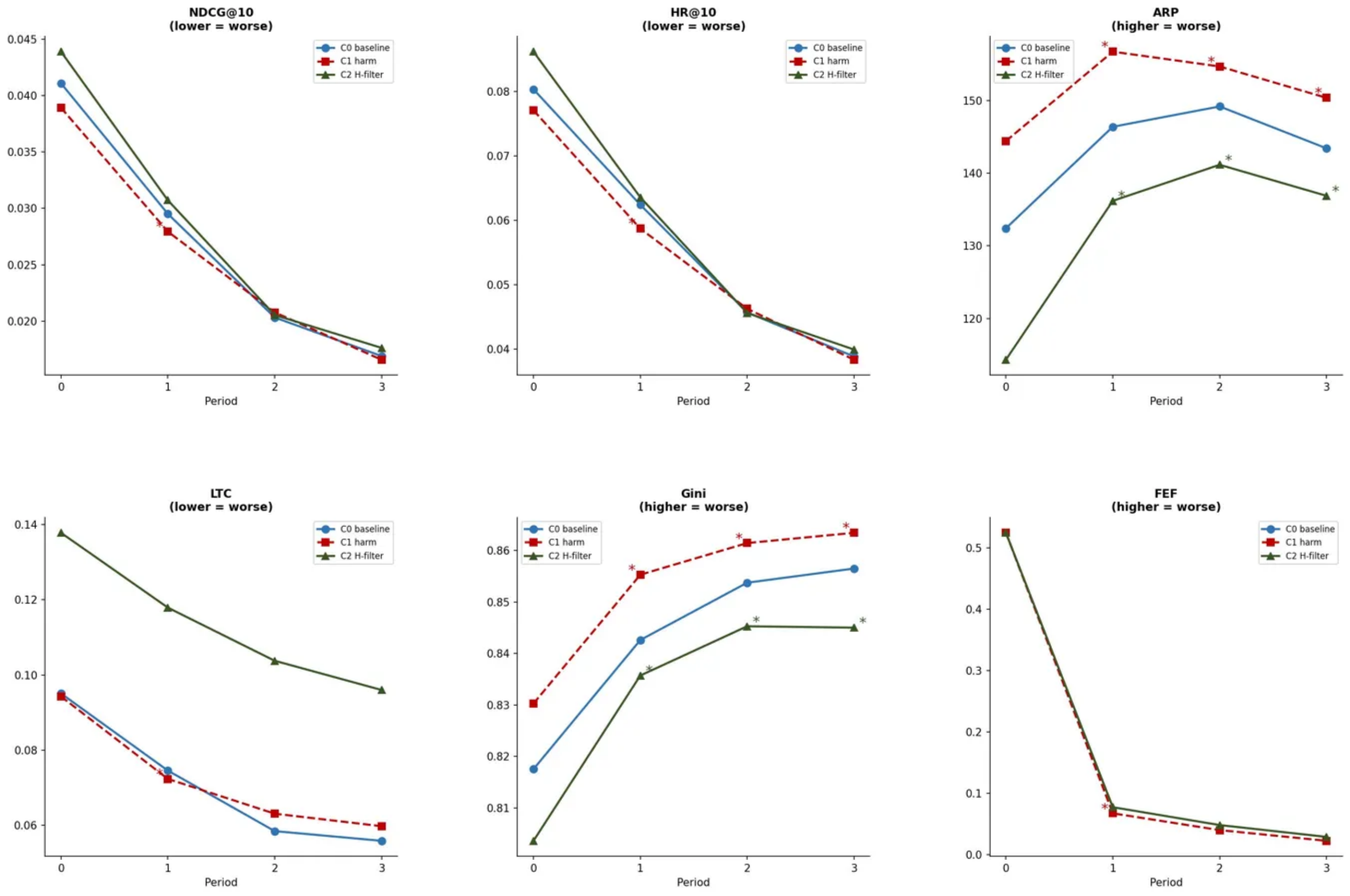}
    \caption{Period-wise trajectories of $\NDCG{10}$, $\HR{10}$, $\ARP$, $\LTC$, $\Gini$ and FEF for \C{0}, \C{1} and \C{2} on Amazon-Books over three simulated deployment periods (period~0 is the initial model). C1 ARP stays above C2 in every period.}
    \label{fig:trajectory}
\end{figure*}

On Amazon-Books, C1 keeps ARP above C0 in every period and C2 keeps it below C1 throughout; on MovieLens-1M, the C1 excess is confined to the first retraining period.
\Cref{fig:trajectory} plots the period-wise trajectories of six metrics on Amazon-Books under all three conditions; the MovieLens-1M trajectories are given in the text.

On Amazon-Books, C1 keeps ARP above C0 in all three periods (156.7, 154.7, 150.4 against 146.4, 149.2, 143.4), while C2 stays below both (136.2, 141.2, 136.9). On MovieLens-1M, C1 exceeds C0 after the first retraining period (1646.1 against 1279.3, with C2 at 1313.4, which removes 90.7\% of the excess), but not after the second (1226.3 against 1223.5, $p=0.796$) or the third (1203.4 against 1203.1, $p=0.946$); at periods 2 and 3, C2 lies above C1 (1256.9 and 1217.5 against 1226.3 and 1203.4).

The False Evidence Fraction (FEF) on Amazon-Books falls under both conditions, from 0.525 in period 0 to 0.068 (C1) and 0.078 (C2) in period 1 and to 0.023 and 0.029 in period 3, so the decline is not specific to the filter; we did not isolate its cause. On MovieLens-1M, FEF stays between 0.286 and 0.306 under both conditions.

On MovieLens-1M the period-3 gate ablation does not separate the gates, because the unfiltered configuration already reaches ARP 1208.3 against 1203.1 for C0. On Amazon-Books the partial-gate configurations produced no synthetic pairs at period 3, so that ablation is uninformative and we do not interpret it. The period-3 $\tau$ sweep on MovieLens-1M gives the lowest ARP at $\tau = 0.25$ (1189.8), but the main period-3 run, which also injects 2915 pairs at $\tau = 0.25$, gives 1217.5 and the all-gates ablation row (1970 pairs) gives 1232.9, so three period-3 runs at the same nominal threshold span 43 ARP units and the thresholds are not separated at this resolution.

\subsection{Limitations}
\label{sec:limits}

Several boundaries limit the scope of these findings, discussed in turn below.
The \textsc{LLM} used throughout, Mistral-7B-Instruct-v0.3,
represents the class of compact, locally deployable models
that practitioners with standard \textsc{GPU} infrastructure
can run without \textsc{API} dependency.
Larger closed-source models such as GPT-4 may hallucinate at
lower rates, potentially reducing the volume of claims filtered
by \gate{2}; the framework itself is model-agnostic and applies
the same taxonomy logic regardless of hallucination prevalence,
but cross-\textsc{LLM} validation is a future direction to this study.

The recommendation model is LightGCN in all experiments.
The filter operates upstream of model training and does not
depend on any architectural property of LightGCN specifically;
it modifies the training graph, which is an input to any
interaction-based recommender, but direct replication with
SASRec, SimGCL, or other architectures has not been performed
and is left as future work.

The feedback loop simulation uses a deterministic click rule
that approximates but does not reproduce real user behaviour.
Real users are noisier, more context-sensitive, and less
consistent than any fixed interaction model captures.
Whether the period-wise effects reported here would grow or shrink under real user behaviour is left to online evaluation.

On Amazon-Books the partial-gate configurations produced no synthetic pairs at period 3, so that ablation is uninformative; we have not established the cause and do not attribute it to catalogue sparsity.

Finally, a three-point analysis of $\lambda \in \{0.25, 0.50, 0.75\}$ at fixed $\tau = 0.25$ (Appendix~\ref{app:ablations}) gives C2 ARP between 1697.7 and 1731.9, all below C1 (1781.5), and LTC between 0.0694 and 0.0849, all above C1 (0.0514). The ARP spread of 34.2 units is larger than the 5.4-unit gap between C2 and C0, so the choice of $\lambda$ may matter within this range, and practitioners applying HAFAR to new datasets should treat $\lambda$ as a tunable parameter rather than a universal constant.

We report a single training run per configuration in the main comparison, so we cannot give confidence intervals for the differences between conditions. The few settings that were trained more than once differ: MovieLens-1M C2 at $\tau = 0.25$ gives ARP 1724.7 in the main run and 1719.7 in the threshold sweep, and the period-3 runs at $\tau = 0.25$ give 1217.5 (main trajectory), 1189.8 (threshold sweep) and 1232.9 (gate ablation). On Amazon-Books, C2 at $\tau = 0.40$ gives ARP 113.9 and NDCG@10 0.0435 in the main run and 113.5 and 0.0442 in the sweep. We therefore cannot say how large run-to-run variation is, and we do not interpret ARP gaps of a few units on MovieLens-1M, including the 5.4-unit gap between C2 and C0. The thresholds $\tau$ were examined on the test split (\cref{sec:step3}), and the MovieLens-1M Gate 1 evidence uses ratings from the validation and test periods (\cref{sec:conditions}), so the reported C2 results are not a clean held-out estimate.

The Amazon-Books comparison between C2 and C1 differs in item-selection rule as well as in filtering, with a mean injected-item popularity of 30.7 under C2 and 421.4 under C1, and the single-period C0 and C1 models were trained for at most 120 epochs against 200 for C2. In the gate-ablation results, the four configurations that injected no synthetic pairs, and so train on the unaugmented graph for 200 epochs, reach ARP 116.0 to 116.9 and NDCG@10 0.0454 to 0.0460, against 132.4 and 0.0411 for the 120-epoch C0 and 113.9 and 0.0435 for C2. We therefore read the Amazon-Books results as consistent in direction with the MovieLens-1M findings, not as an estimate of the filter's effect.

A non-significant difference, such as the NDCG@10 and LTC differences between C2 and C0 on MovieLens-1M, does not establish equivalence; we report point estimates alongside $p$-values and have not run equivalence tests. The taxonomy labels follow from fixed evidence thresholds ($\tau_S$ and $\tau_C$) and have not been validated against human judgement of whether a claim is hallucinated. Finally, we compare C2 only with C0 and C1; the paper does not report a comparison with post-hoc re-ranking or with the LLM-based filters discussed in \cref{sec:related:llmrs}.

%% ============================================================
%%  SECTION 7 — Conclusion
%% ============================================================

\section{Conclusion}
\label{sec:conclusion}

\textsc{LLM}-generated user profiles carry hallucinated preference claims that quietly corrupt recommender training data. These claims inflate popularity bias, suppress long-tail coverage and degrade exposure equity, while standard accuracy metrics change comparatively little.
Prior work on LLM-augmented recommenders has largely treated generated signals as trustworthy or has handled their noise during training, and debiasing methods act on observed interaction data. To our knowledge, none audits generated preference claims against the user's own history before training.
Because the bias enters through the training data, we intervene upstream, before the corrupted signal reaches the training graph. We support this with four contributions.
First, we demonstrated the harm on two datasets: na{\"i}ve
\textsc{LLM} augmentation raises $\ARP$ by $62.1$ units
on MovieLens-1M and $17.68$ units on Amazon-Books relative
to no-augmentation baselines, with ARP effects confirmed at $p<0.001$ on both datasets.
Second, we introduced a four-category hallucination taxonomy,
Supported, Contradicted, Unverifiable, and Label-Unstable,
grounded in a user-specific evidence function, and derived a
per-user H-score diagnostic that summarises profile reliability
in a single scalar.
Population-level H-scores of $\bar{H}_{0.5}=0.29$ and $\bar{H}_{0.5}=0.26$ indicate that a substantial share of generated claims is contradicted by, or cannot be verified against, user records.
Third, the three-gate pre-training filter recovers $91.3\%$ of the $\ARP$ degradation and restores $\LTC$ on MovieLens-1M. $\NDCG{10}$ shows no significant change from C0 ($p = 0.45$), so we find no accuracy cost, although a non-significant test does not establish equivalence. On Amazon-Books the filtered condition improves all six metrics, but it differs from C1 in item-selection rule and from the single-period C0 and C1 in training length, so we do not attribute that gain to filtering alone.
Fourth, the three-period simulation shows that the ARP excess of naïve augmentation persists in every period on Amazon-Books. On MovieLens-1M, it appears in the first retraining period and is not detectable in the second or third ($p = 0.80$ and $p = 0.95$). HAFAR keeps ARP below the naïve condition in every period on Amazon-Books and in the first period on MovieLens-1M.

These results come with clear scope boundaries. Each condition was trained once, the thresholds were examined on the test split, and the Amazon-Books comparison confounds filtering with item selection and training length (\cref{sec:limits}).
All experiments use Mistral-7B-Instruct-v0.3; the filter
architecture is model-agnostic, but whether hallucination rates
and taxonomy distributions generalise to larger or differently
trained models remains to be validated.
LightGCN serves as the backbone throughout. Because the filter modifies the training data rather than the model architecture, it applies upstream of any interaction-based recommender, although direct replication with other architectures has not been performed.
The feedback loop simulation uses a deterministic click model, and whether its period-wise effects would grow or shrink under real user behaviour remains open.

Four directions follow directly from this work.
Applying \textsc{HAFAR} upstream of the transformer-based sequential recommenders SASRec and BERT4Rec, and of the graph contrastive model SimGCL, would test
whether the architecture-agnostic claim holds empirically across
model families with fundamentally different training objectives.
Real-world A/B testing against unfiltered \textsc{LLM}
augmentation in a live pipeline would replace simulated click
models with genuine user behaviour and close the validity gap
that the deterministic simulation leaves open.
A third direction is adaptive calibration of $\tau$, in which the H-score threshold varies with a user's history length and with the richness of the available ontology. Such a threshold would be more permissive for data-rich users and more conservative for sparse ones.
Finally, the H-score could serve directly as a reward signal for \textsc{LLM} fine-tuning. Rather than filtering hallucinations out of the training pipeline, this would train the \textsc{LLM} to generate fewer of them in the first place.

   \backmatter

\bmhead{Acknowledgements}
Support from the Basic Research Program of HSE University is gratefully acknowledged (HSE-BR-2025-025).
The MovieLens-1M dataset was provided by GroupLens Research at the University of Minnesota~\citep{harper2015movielens}.
The Amazon-Books dataset is drawn from the Amazon product review corpus~\citep{he2016upsdowns}.
This research was supported in part by computational resources of HPC facilities at HSE University~\citep{kostenetskiy2021hpc}.

\section*{Declarations}
\begin{itemize}
\item \textbf{Funding:} This work is an output of a research project (HSE-BR-2025-025) implemented as part of the Basic Research Program at HSE University.
\item \textbf{Competing interests:} The authors have no competing interests to declare that are relevant to the content of this article.
\item \textbf{Ethics approval and consent to participate:} Not applicable. The study uses only public, anonymised benchmark datasets.
\item \textbf{Consent for publication:} Not applicable.
\item \textbf{Data availability:} The MovieLens-1M dataset is publicly available at \url{https://grouplens.org/datasets/movielens/1m/}. The Amazon-Books dataset is available at \url{https://cseweb.ucsd.edu/~jmcauley/datasets/amazon_v2/}. The data splits, generated profiles, taxonomy labels and per-seed metrics are available in the repository listed under Code availability.
\item \textbf{Materials availability:} Not applicable.
\item \textbf{Code availability:} \url{https://github.com/BaberFaisal/Hallucination-Aware-Filtering-for-LLM-Augmented-Recommender-Systems}
\item \textbf{Author contribution:} F.B.: Conceptualisation, Methodology, Software, Validation, Formal analysis, Investigation, Data curation, Writing -- original draft, Visualisation. D.I.I.: Formal analysis, Writing -- review \& editing. M.S.: Validation.
\end{itemize}

\begin{appendices}
\renewcommand{\thetable}{\thesection\arabic{table}}
\section{Pooled Taxonomy Fractions}
\label{app:seeds}
\setcounter{table}{0}

\Cref{tab:seed_variance} reports the pooled taxonomy fractions and the population mean H-score for both datasets.

\noindent

\begin{table}[ht]
    \caption{Pooled taxonomy fractions and population mean H-score on MovieLens-1M and Amazon-Books.}
    \label{tab:seed_variance}
    \centering
        \begin{tabular}{@{} l l r r r r @{}}
        \toprule
        \textbf{Dataset} &
        \textbf{Seed} &
        \textbf{$\Sup$ (\%)} &
        \textbf{$\Con$ (\%)} &
        \textbf{$\Unv$ (\%)} &
        \textbf{$H(u)$ (mean)} \\
        \midrule
        MovieLens-1M
            & \textit{All} & 59.4 & 25.9 & 3.9 &
              0.2914\tnote{a} \\
        \midrule
        Amazon-Books
            & \textit{All} & 48.1 & 3.0 & 45.7 &
              0.2609\tnote{b} \\
        \bottomrule
        \end{tabular}
        \begin{tablenotes}[flushleft]\small
            \item[\textit{a}]
                $\bar{H}_{0.5} = 0.2914$ is the population mean
                H-score averaged across all three seeds and across
                all users; reported as the headline diagnostic
                in \cref{sec:step2}.
            \item[\textit{b}]
                Amazon-Books $H(u)$ is computed on the first valid seed of each user.
        \end{tablenotes}
\end{table}

\section{Extended Ablations}
\label{app:ablations}
\setcounter{table}{0}

\Cref{tab:lambda_sensitivity} reports a three-point sensitivity analysis of the Unverifiable claim weight $\lambda$ on MovieLens-1M at fixed $\tau = 0.25$.
\begin{table}[ht]
    \caption{$\lambdaUV$ sensitivity analysis on MovieLens-1M.
             Metrics are evaluated on the \C{2} condition for
             $\lambdaUV \in \{0.25, 0.50, 0.75\}$.}
    \label{tab:lambda_sensitivity}
    \centering
    \scriptsize
    \setlength{\tabcolsep}{4pt}
    \renewcommand{\arraystretch}{0.85}
        \begin{tabular}{@{} l r r r r @{}}
        \toprule
        \textbf{$\lambdaUV$} &
        \textbf{$\ARP$} &
        \textbf{$\LTC$} &
        \textbf{$\Gini$} &
        \textbf{$\NDCG{10}$} \\
        \midrule
        $0.25$
            & 1731.9505 & 0.0694 & 0.8572 & 0.2156 \\
        $0.50$
            & 1724.7278 & 0.0817 & 0.8599 & 0.2119 \\
        $0.75$
            & 1697.7041 & 0.0849 & 0.8578 & 0.2139 \\
        \midrule
        \C{0} ref.
            & 1719.3513 & 0.0768 & 0.8583 & 0.2100 \\
        \C{1} ref.
            & 1781.4799 & 0.0514 & 0.8664 & 0.2187 \\
        \bottomrule
        \end{tabular}
        \begin{tablenotes}[flushleft]\scriptsize
            \item[]
                All three $\lambdaUV$ conditions trained with
                $\tau = 0.25$ fixed, 80 epochs max,
                patience $10$.
                \C{0} and \C{1} reference values are fixed
                across all $\lambdaUV$ values. Minor metric differences relative to the C2 results arise from independent training runs and stochastic optimization effects.
        \end{tablenotes}
\end{table}
\section{Full Statistical Test Results}
\label{app:stats}
\setcounter{table}{0}

\Cref{tab:full_stats} reports complete Wilcoxon signed-rank
and permutation test statistics for all primary pairwise
comparisons across both datasets.

\vspace{2pt}

\begin{table}[ht]
    \caption{Full statistical test results for all primary
             pairwise comparisons.
             $W$: Wilcoxon signed-rank statistic on per-user
             $\NDCG{10}$.
             $p_W$: Wilcoxon $p$-value.
             $p_{\mathrm{perm}}$: paired permutation
             $p$-value on
             $\ARP$, $\LTC$, $\Gini$.}
    \label{tab:full_stats}
    \centering
    \scriptsize
    \setlength{\tabcolsep}{3pt}
    \renewcommand{\arraystretch}{0.7}
        \begin{tabular}{@{} l l l r r r @{}}
        \toprule
        \textbf{Dataset} &
        \textbf{Comparison} &
        \textbf{Metric} &
        {$W$} &
        {$p_W$} &
        {$p_{\mathrm{perm}}$} \\
        \midrule
        %% ── ML-1M C1 vs C0 ────────────────────────────────
        ML-1M & \C{1} vs \C{0} & $\NDCG{10}$
            & 333219.5 & 0.0059 & {} \\
        ML-1M & \C{1} vs \C{0} & $\ARP$
            & {} & {} & 0.0005 \\
        ML-1M & \C{1} vs \C{0} & $\LTC$
            & {} & {} & 0.0015 \\
        \midrule
        %% ── ML-1M C2 vs C0 ────────────────────────────────
        ML-1M & \C{2} vs \C{0} & $\NDCG{10}$
            & 356743.0 & 0.4473 & {} \\
        ML-1M & \C{2} vs \C{0} & $\ARP$
            & {} & {} & 0.7481 \\
        ML-1M & \C{2} vs \C{0} & $\LTC$
            & {} & {} & 1.0000 \\
        \midrule
        %% ── ML-1M C2 vs C1 ────────────────────────────────
        ML-1M & \C{2} vs \C{1} & $\NDCG{10}$
            & 350491.0 & 0.1913 & {} \\
        ML-1M & \C{2} vs \C{1} & $\ARP$
            & {} & {} & 0.0005 \\
        ML-1M & \C{2} vs \C{1} & $\LTC$
            & {} & {} & 0.0030 \\
        \midrule
        %% ── Books C1 vs C0 ────────────────────────────────
        Books & \C{1} vs \C{0} & $\NDCG{10}$
            & 354696462.0 & 0.0003 & {} \\
        Books & \C{1} vs \C{0} & $\ARP$
            & {} & {} & 0.0005 \\
        Books & \C{1} vs \C{0} & $\LTC$
            & {} & {} & 0.0005 \\
        Books & \C{1} vs \C{0} & $\Gini$
            & {} & {} & 0.0005 \\
        \midrule
        %% ── Books C2 vs C0 ────────────────────────────────
        Books & \C{2} vs \C{0} & $\NDCG{10}$
            & 355055173.5 & 0.0006 & {} \\
        Books & \C{2} vs \C{0} & $\ARP$
            & {} & {} & 0.0005 \\
        Books & \C{2} vs \C{0} & $\LTC$
            & {} & {} & 0.0005 \\
        Books & \C{2} vs \C{0} & $\Gini$
            & {} & {} & 0.0005 \\
        \midrule
        %% ── Books C2 vs C1 ────────────────────────────────
        Books & \C{2} vs \C{1} & $\NDCG{10}$
            & 351369340.5 & 0.0001 & {} \\
        Books & \C{2} vs \C{1} & $\ARP$
            & {} & {} & 0.0005 \\
        Books & \C{2} vs \C{1} & $\LTC$
            & {} & {} & 0.0005 \\
        Books & \C{2} vs \C{1} & $\Gini$
            & {} & {} & 0.0005 \\
        \bottomrule
        \end{tabular}
        \begin{tablenotes}[flushleft]\scriptsize
            \item
                Wilcoxon $W$ statistic is only computed for
                $\NDCG{10}$ (per-user paired test).
                Permutation $p$-values are only computed for
                $\ARP$, $\LTC$, $\Gini$.
                ML-1M $=$ MovieLens-1M. A permutation $p$-value of 0.0005 is the smallest attainable with $B = 2000$ ($1/2001$). Holm's correction across the 21 comparisons leaves all 17 results with $p < 0.05$ significant.
        \end{tablenotes}
\end{table}
\end{appendices}
\bibliography{references}
\end{document}